\documentclass[12pt,letterpaper]{article}
\usepackage[T1]{fontenc}
\usepackage[utf8]{inputenc}
\usepackage[letterpaper,top=1.25in,bottom=1.25in,left=1.25in,right=1.25in,
            headheight=15pt,headsep=16pt,footskip=30pt]{geometry}
\usepackage{amsmath,amssymb,amsthm}
\usepackage[sc]{mathpazo}
\usepackage{courier}
\usepackage{microtype,booktabs,enumitem,fancyhdr,needspace}
\usepackage[round,authoryear]{natbib}
\usepackage{xcolor}
\definecolor{ink}{RGB}{25,65,95}
\usepackage[unicode,colorlinks=true,allcolors=ink,
  pdftitle={Kidney Exchange with Outside Options},
  pdfauthor={Bertan Turhan}]{hyperref}
\setlist[enumerate]{label=\textup{(\roman*)},leftmargin=2.2em,itemsep=2pt,topsep=4pt}
\newtheorem{theorem}{Theorem}
\newtheorem{proposition}{Proposition}
\newtheorem{lemma}{Lemma}
\newtheorem{corollary}{Corollary}
\theoremstyle{definition}
\newtheorem{definition}{Definition}
\newtheorem{example}{Example}
\newtheorem{remark}{Remark}
\newcommand{\cM}{\mathcal M}
\newcommand{\cI}{\mathcal I}
\newcommand{\cO}{\mathcal O}
\newcommand{\cF}{\mathcal F}
\newcommand{\cE}{\mathcal E}
\newcommand{\cA}{\mathcal A}
\newcommand{\cB}{\mathcal B}
\newcommand{\cD}{\mathcal D}

\newcommand{\gale}{\succeq_G}
\newcommand{\seq}{X^{\mathrm{seq}}}
\newcommand{\opt}{X^*}
\newcommand{\ro}{r_{\cO}}
\newcommand{\rf}{r_{\cF}}
\newcommand{\cC}{\mathcal C}

\title{\vspace{-1.8em}\LARGE\bfseries Kidney Exchange with Outside Options}
\author{Bertan Turhan\thanks{Department of Economics, Iowa State University.
  Email: \href{mailto:bertan@iastate.edu}{bertan@iastate.edu}. \newline \textbf{Use of AI Tools:} I used Claude Fable 5.2 and ChatGPT 6.3 Astra Pro to conduct the numerical simulation analysis, improve the exposition and writing, and checking the proofs. I also used Refine.ink to check the mathematical proofs. I take full responsibility for the scientific content of the paper.}}
\date{}

\begin{document}
\maketitle
\vspace{-2.4em}
\begin{abstract}
Can a kidney exchange program commit to a matching before learning who
can receive a transplant outside the exchange? We compare joint allocation
with a procedure that first selects a priority exchange and then assigns
outside options to the remaining patients. With a fixed priority order,
this procedure guarantees two-thirds of the maximum number of transplants.
A uniformly random order raises the sharp guarantee to seven-ninths in
expectation. When patients prefer exchange to an outside transplant, these guarantees are optimal among deterministic and randomized rules, respectively,
that weakly benefit every patient when an outside option is added. Random priority also prevents profitable concealment of eligibility and is optimal among ex post efficient lotteries with this incentive property. We characterize when commitment preserves the recipient set or the transplant count. We also quantify the cost of coordination to patients who give up an exchange. When all outside options share an eligibility list, the minimum number of such patients equals both the number of new recipients and the largest gain at any priority cutoff. \\

\textbf{JEL Codes}: D47, C78, D82, D61, I11

\textbf{Keywords:} Kidney exchange, outside options, sequential allocation, random priority, strategy-proofness, welfare monotonicity, matroid elongation.
\end{abstract}

\section{Introduction}\label{sec:intro}

Consider a kidney exchange program in which each patient has a willing but incompatible donor. The program matches patient–donor pairs so that the donor in each pair donates a kidney to the patient in the other pair. Suppose that two pairs can each exchange with a third pair, but only one of the two patients has an outside option—an opportunity to receive a transplant without participating in an exchange. Should the program take this outside option into account when choosing between the two pairs? The following three-pair example shows how committing to an exchange before learning which patients have outside options can reduce the total number of transplants.

\Needspace{6\baselineskip}
\begin{example}\label{ex:star}
Three patient--donor pairs have priority order $1,2,3$. Pair $1$ can
exchange with either of the others, who cannot exchange with each
other. Only patient $2$ has an outside option. Following priority
in the exchange alone matches $1$ with $2$, leaving $3$ unserved
and the option unused. Matching $1$ with $3$ and assigning the
outside option to $2$ serves all three patients.
\end{example}

\Needspace{7\baselineskip}
Both allocations use one exchange. The extra transplant comes from
knowing which patient can give up an exchange and still receive a
kidney.\footnote{For related uses of eligibility information in
allocation problems, see \citet{PSUY24} and \citet{evren2026reserve}.}
If patient $2$ prefers exchange, however, she bears the cost of serving
patient $3$ and can recover her preferred route by concealing her
eligibility. How many transplants can a program guarantee while
protecting patients against such losses?

We extend the pairwise exchange model of \citet{RSU05}. Each outside
option can serve one eligible patient without changing exchange
opportunities among the remaining pairs. Examples include a direct
donation from a nondirected donor, treatment enabling a patient to
receive her own donor's kidney, and an idealized guarantee of a future
transplant through list exchange.\footnote{Actual waiting-list priority
provides a contingent claim \citep{RSU04,Yilmaz11}.
Section~\ref{sec:policy} discusses the scope of each interpretation.}
\emph{Integrated priority} assigns both routes jointly.
\emph{Sequential priority}, or \emph{exchange-first}, fixes the priority
exchange before assigning outside options to the remaining patients.
Both procedures use the same strict priority order.

Our main results give sharp guarantees for exchange-first relative
to the maximum feasible transplant count. With a fixed order, the
procedure guarantees $2/3$ of the maximum, with equality in
Example~\ref{ex:star} (Theorem~\ref{thm:bound}). Drawing a single order
uniformly at random and using it in both stages raises the guarantee
to $7/9$ in expectation (Theorem~\ref{thm:random}).

These bounds have a welfare interpretation when patients prefer
exchange to an outside transplant. Welfare monotonicity requires that
adding an outside option leave every patient weakly better off. An
incentive requirement rules out gains from concealing eligibility.
Either requirement alone imposes the $2/3$ ceiling on deterministic
rules, and sequential priority satisfies both (Theorem~\ref{thm:limits}).
For lotteries we compare outcomes by stochastic dominance. Welfare
monotonicity alone imposes the $7/9$ ceiling, even if the rule can
select inefficient outcomes. The incentive requirement imposes the
same ceiling on ex post efficient lotteries. Uniform random priority
satisfies both requirements and is ex post efficient
(Propositions~\ref{prop:routes} and~\ref{prop:lotteries}).

The welfare ceiling comes from three mutually compatible patients.
Consider three markets in which a different patient has a private
outside option. In each market, a high transplant count requires high
exchange probabilities for the other two patients. Adding the remaining
private options leads to the same market in all three cases. Welfare
monotonicity carries all three pairs of claims into that market, where
only two patients can exchange.

To show that uniform random priority guarantees at least $7/9$ on
every graph, we use the Gallai--Edmonds decomposition. Under the priority exchange, each underdemanded component
can leave at most its lowest-priority patient unmatched. The relative
priorities of these patients determine which components are fully
covered. We compare those components with the ones fully covered by
a maximum exchange chosen to make the best use of outside options. This comparison bounds the expected loss by $2/9$
of the optimum.

When patients care only about receiving a transplant, both procedures
are strategy-proof and adding an outside option preserves every
previous recipient. Integrated priority maximizes the number served
at every priority cutoff (Theorem~\ref{thm:restricted} and
Proposition~\ref{strategy-proofness}). At each cutoff, the loss from
commitment depends on how many outside options the patients left
behind can use (Proposition~\ref{prop:prefix}).

When do the procedures select the same recipients for every graph
and order? In a pool of $n$ patients, let $q$ be the largest number of patients who can jointly
use outside options. If every group of at most $q$ can do so, outside
feasibility is \emph{uniform}. The family of transplantable sets is then
the $q$-fold elongation of the matching matroid, and the program may
commit before learning either the lists or the capacity
(Theorem~\ref{thm:universal}). Theorem~\ref{thm:characterization} shows that uniformity is also
necessary, with one exception. When $q=n-1$, exactly one group of
$n-1$ patients may be unable to use the outside options jointly,
provided every proper subset of that group can do so. If the program
might have no usable option, a first stage that always reproduces the
integrated recipient set must select exactly the priority exchange
recipients before learning eligibility (Corollary~\ref{cor:blind}).

Preserving the count alone is less demanding. Pairwise exchange leaves
a group whose size has the same parity as the pool size $n$. The two
procedures agree in count for every graph and priority order if and
only if each such group $U$ can use $\min\{|U|,q\}$ outside options
(Theorem~\ref{thm:counts}).

For a fixed graph, only the eligibility of patients whom some maximum
exchange leaves unmatched can affect the recipient sets. Uniformity
among these \emph{underdemanded} patients suffices to preserve
recipients (Proposition~\ref{prop:underdemanded}). Commitment preserves
recipients for every eligibility system and order precisely when one
matching covers everyone with a compatible partner
(Proposition~\ref{prop:graphs}).

The distributional cost can be substantial even when the counts
agree. Under a common eligibility list, the minimum number of patients who must
give up an exchange to implement the integrated recipient set efficiently
equals both the number of new recipients and the largest gain at any
priority cutoff
(Proposition~\ref{prop:switch}). When patients prefer exchange, an efficient,
welfare-monotone deterministic rule must keep the exchange recipients
fixed across outside systems (Proposition~\ref{prop:invariance}).

In $1{,}000$ simulated pools of $100$ pairs with ten outside options,
random priority and a $10\%$ probability of common-list eligibility,
coordination increases the count in $63.4\%$ of pools, adding $1.051$
transplants per pool on average. At $50\%$ eligibility the counts agree
in every pool, yet the recipient sets differ in $74.2\%$. Among pools
with different recipients, the median rank of the highest-priority
entrant is $19$, and an average of $1.69$ patients must give up an exchange
(Tables~\ref{tab:large} and~\ref{tab:magnitudes}).

\subsection{Related literature}\label{sec:literature}

\paragraph{Priority and transplant maximization.}
\citet{AK20} study treatment that changes blood-group compatibility and
can create exchange edges. In our model an outside option serves one
patient without changing compatibility among other pairs. In terms
of feasibility, an option acts like an altruistic donor initiating a
one-recipient chain. \citet[Proposition~4]{Kratz24} establishes the
matroid property for pairwise exchange with such short chains. We
use the decomposition of this matroid into an exchange matroid and
an outside-option matroid to study which decisions can be made before
eligibility is known. The decomposition identifies when commitment
is lossless and which patients' eligibility matters for that comparison.

\paragraph{Pairwise exchange and random priority.}
\citet{RSU05} establish the matching matroid structure of pairwise
kidney exchange and analyze priority and egalitarian mechanisms under
dichotomous preferences. See also \citet{BM04} on random matching and
\citet{Okumura14} on priority matchings. Our proof of the random-priority
guarantee builds on the component ordering in
\citet[Section~3.4]{RSU05}. We exploit the distribution of the lowest
priority within each component and compare the resulting exchange
with a maximum exchange chosen using outside eligibility. Other work
allows larger cycles and chains \citep{RSU07,Rees09} or the participation
of compatible pairs \citep{SU14,SUY20}.

\paragraph{Multi-channel donation and outside options.}
\citet{RSU04} introduce living-donor and list exchanges, and
\citet{RSUDS06} study how list exchange and nondirected donation can
be combined with paired donation via chains. \citet{Yilmaz11} analyzes
efficient and egalitarian allocations when patients distinguish
between living- and deceased-donor kidneys. \citet{Yilmaz14}
characterizes maximum-transplant outcomes with paired list exchange.
Related questions arise in liver exchange \citep{SU17}. Our model
compares the timing of exchange decisions across channels. It also
distinguishes the loss in transplant count from the number of patients
who must change routes to implement an integrated priority allocation.

\paragraph{Incentives, fragmentation, and sequential allocation.}
Hospital participation and withholding of pairs can affect the
efficiency of kidney exchange \citep{Agarwal19,AR14,TP15}.
\citet{AshlagiEtAl15} study worst-case performance under hospital
incentives and develop a randomized strategy-proof mechanism.
\citet{BlomEtAl24} study how to prevent agents from profitably
revising proposed exchanges. Here a single program serves a fixed
pool. An individual patient can conceal her own opportunities, and
an additional option can lower her welfare by displacing her from
exchange. The sharp deterministic and randomized guarantees measure
how much the program can promise while protecting patients against
these losses. Related work considers priority and preferences in
kidney exchange \citep{NR17,BMR09} and the order in which scarce
resources are allocated \citep{Kesten09,SU10,PSUY24,evren2026reserve}.

\section{Model}\label{sec:model}

\subsection{Pairwise exchange and outside options}
Each patient $i$ in $N=\{1,\ldots,n\}$, $n\geq 2$, has a willing
but incompatible donor $d_i$. We identify each pair by its patient.
The symmetric binary matrix $R=(r_{ij})_{i,j\in N}$ has zero diagonal.
For $i\ne j$, $r_{ij}=1$ precisely when $d_i$ can donate to $j$ and
$d_j$ can donate to $i$.

A \emph{matching} is a map $\mu\colon N\to N$ with $\mu(\mu(i))=i$
for every $i$ and $r_{i,\mu(i)}=1$ whenever $\mu(i)\ne i$.
If $\mu(i)=i$, patient $i$ remains unmatched. If $\mu(i)=j\ne i$,
pairs $i$ and $j$ exchange donors. Write $\cM$ for the set of matchings and
$M_\mu=\{i\in N\mid \mu(i)\ne i\}$ for the exchange recipients.

Let $K$ be a finite set of \emph{outside options} disjoint from $N$.
Each $k\in K$ can serve one patient from its eligibility list
$N_k\subseteq N$ or remain unused. Using an option leaves compatibility
among the remaining pairs unchanged and creates no new options.

An \emph{outcome} $(\mu,\sigma)$ consists of a matching $\mu\in\cM$
and an injective assignment $\sigma\colon S_\sigma\to K$ with
$S_\sigma\subseteq N\setminus M_\mu$ and $i\in N_{\sigma(i)}$ for
each $i\in S_\sigma$. Let $\cA$ be the set of outcomes and
$T(\mu,\sigma)=M_\mu\cup S_\sigma$ the recipient set. We count only
patients in $N$. The three families below describe whom exchange,
outside options, or the two together can serve.
\begin{align*}
 \cI&=\{I\subseteq N\mid I\subseteq M_\mu\text{ for some }\mu\in\cM\},\\
 \cO&=\{J\subseteq N\mid \text{the members of }J\text{ can use distinct eligible outside options}\},\\
 \cF&=\{X\subseteq N\mid X\subseteq T(\mu,\sigma)
                    \text{ for some }(\mu,\sigma)\in\cA\}.
\end{align*}

The families $\cI$ and $\cF$ are downward closed. A set $X$ is
\emph{transplantable} if one outcome serves all its members, possibly
alongside others. For example, if only pairs $1$ and $2$ can exchange
and $K=\varnothing$, then $\{1\}\in\cF$, although serving $1$ also
requires serving $2$. Every inclusion-maximal $X\in\cF$ is an exact
recipient set, since any outcome covering $X$ satisfies
$X\subseteq T(\mu,\sigma)\in\cF$ and hence $X=T(\mu,\sigma)$.

For each $P\subseteq N$, let $\rho(P),\ro(P),\rf(P)$ denote the
largest sizes of subsets of $P$ belonging to $\cI,\cO,\cF$, respectively.
In particular, $\rho(P)$ counts patients in $P$ that a matching can
cover using partners anywhere in $N$. Let $g=\rho(N)$ and $q=\ro(N)$.

\begin{definition}\label{def:uniform}
Outside feasibility is \emph{uniform} if
$$\cO=U_{q,n}=\{J\subseteq N\mid |J|\le q\}.$$
Eligibility is \emph{universal} if $N_k=N$ for every $k\in K$.
\end{definition}

Universal eligibility implies uniformity with $q=\min\{n,|K|\}$. To
see why the converse fails, consider $N=\{1,2,3\}$ and two outside options with eligibility
sets $N$ and $\{1,2\}$. Every pair of patients can use the outside options
together, even though patient $3$ can use only the first outside option. Hence
$\cO=U_{2,3}$. The capacity $q$ is determined jointly by all eligibility lists.

\subsection{Preferences and priority}\label{sec:priority}
Until Section~\ref{sec:welfare}, we assume that each patient strictly prefers a transplant
to none and is indifferent among all transplants. An outcome is
\emph{Pareto efficient} if no feasible outcome serves a strict superset
of its recipients. Equivalently, its transplanted set is maximal in
$\cF$.

Fix a strict order of patients and label them in order of priority,
with $1$ first. Write $[k]=\{1,\dots,k\}$ and $[0]=\varnothing$. The
set $X$ \emph{Gale-dominates} $Y$, denoted by $X\gale Y$, if
\[
         |X\cap[k]|\ge |Y\cap[k]|\qquad(k=1,\dots,n).
\]
Thus $X$ serves at least as many patients at each priority cutoff,
including the entire pool. Equality at every cutoff implies $X=Y$.

\paragraph{Priority mechanism.}\label{def:priority}
Start with $\cE^0=\cA$. At step $k$, retain exactly the outcomes in
$\cE^{k-1}$ that serve patient $k$ if any such outcome exists. Otherwise
retain all of $\cE^{k-1}$. Denote the retained family by $\cE^k$.
Select an outcome in $\cE^n$.

All retained outcomes match the same set $\opt$. It has the
lexicographically largest incidence vector in priority order. In
particular, $k\in\opt$ exactly when
$(\opt\cap[k-1])\cup\{k\}\in\cF$. Indeed, any outcome covering the
previously included patients also respects previous exclusions, since
an excluded patient could not be included together with the patients
already retained at that step. With $K=\varnothing$, the procedure
is the priority mechanism of \citet{RSU05}. Write $G$ for its set of
exchange recipients.

\subsection{Sequential priority mechanism}\label{def:sequential}
First, run exchange-only priority and fix the resulting matching.
Next, scan $N\setminus G$ in priority order, starting with $H=\varnothing$.
Include $i$ in $H$ whenever $H\cup\{i\}\in\cO$. Assign the final $H$
to distinct eligible outside options. Denote the resulting set by $\seq=G\cup H$.

The second stage can reassign outside options among patients it has accepted.
The only irreversible decision between stages is the exchange matching.
In both procedures, remaining ties can be resolved by a fixed ordering
of outcomes independent of reports. 

\subsection{Strategy-proofness}\label{sec:reports}
A patient may \textbf{conceal} any subset of her incident exchange edges by
withholding donors or declaring kidneys unacceptable. Formally, patient
$i$ may replace $R$ by a symmetric $R'\le R$ that differs only in
row and column $i$. We also allow her to \textbf{remove} herself from any
subset of the eligibility lists that contain her. She cannot create an
edge, alter another patient's eligibility, or change the priority order.

A rule is \textbf{strategy-proof} if no such unilateral report gives the
patient a strictly preferred outcome, holding all other reports fixed.
We distinguish this domain from the case of verifiable outside
eligibility, where only exchange edges can be concealed.

\section{Matroid representation}\label{sec:matroid}

A matroid on $N$ is a nonempty hereditary family $\cD$ of subsets of
$N$ satisfying augmentation. If $I,J\in\cD$ and $|I|<|J|$, some
$j\in J\setminus I$ satisfies $I\cup\{j\}\in\cD$. Members of $\cD$
are independent. A base of the restriction to $P$ is a maximal
independent subset of $P$. All such bases have size $r(P)$, the rank
of $P$. A circuit is a minimal dependent set. The closure of $P$ consists
of the elements $i$ for which $r(P\cup\{i\})=r(P)$. If $R$ is
independent, the contraction $\cD/R$ has ground set $N\setminus R$
and rank $r(P\cup R)-|R|$ on each $P\subseteq N\setminus R$. We use standard results
on matroids and matroid union from \citet{Oxley11}.

The \emph{greedy base} $B$ is obtained by scanning patients in priority
order, retaining each patient whose addition preserves independence.
After step $k$, $B\cap[k]$ is a base of the restriction to $[k]$.
Consequently $|B\cap[k]|=r([k])$, and $k$ is selected precisely when
$r([k])>r([k-1])$. This gives the following form of Gale's theorem.

\begin{lemma}[\citealp{gale1968optimal}]\label{lem:gale}
The greedy base of a matroid is the unique independent set that
Gale-dominates every independent set.
\end{lemma}

The family $\cI$ is the matching matroid of the exchange graph
\citep{edmonds1965transversals,RSU05}. The family $\cO$ is the
transversal matroid of the patient--outside option eligibility graph
\citep{edmonds1965transversals}. Write $\cD_1\vee\cD_2$ for the
matroid union, whose independent sets are the sets $I_1\cup I_2$
with $I_j\in\cD_j$ for $j=1,2$.

\begin{lemma}\label{lem:union}
The family of transplantable sets satisfies
\[
                     \cF=\cI\vee\cO .
\]
Equivalently, form an augmented graph on $N\sqcup K$ with the exchange
edges and edges $\{i,k\}$ for $i\in N_k$. Then $\cF$ is the restriction
of its matching matroid to $N$. In particular,
\begin{equation}\label{eq:union}
 \rf(P)=\min_{Y\subseteq P}
     \big\{|P\setminus Y|+\rho(Y)+\ro(Y)\big\}
       \qquad(P\subseteq N).
\end{equation}
\end{lemma}

A group is \textbf{transplantable} if and only if it can be partitioned into
a set that exchange can cover and a set that outside options can cover.
Formula~\eqref{eq:union} provides a Hall-type characterization. The
minimum number of patients in $P$ who must remain unserved equals the
largest shortfall across its subsets,
\[
    \max_{Y\subseteq P}\bigl\{|Y|-\rho(Y)-\ro(Y)\bigr\}.
\]

By separating exchange from outside options, the matroid union representation allows us to characterize when the sequential procedure attains the integrated transplant count at every priority cutoff. All proofs appear in
Appendix~\ref{app:proofs}.

For $s\ge0$ an integer, the \emph{$s$-fold elongation} of a matroid
$\cD$ with rank $r$ is
$$\cD^s=\{X\subseteq N\mid |X|\le r(X)+s\}.$$
The shortfall $|X|-r(X)$ is the minimum number of members one must
remove from $X$ to obtain an independent set.

\begin{lemma}\label{lem:elong}
The family $\cD^s$ is the matroid union
$\cD\vee U_{\min\{s,n\},n}$. Its rank is
$r^s(P)=\min\{|P|,r(P)+s\}$.
\end{lemma}

The $s$-fold elongation adds $s$ unrestricted units. A group is
feasible if removing at most $s$ members leaves an independent set
in $\cD$. Thus, the rank of each group increases by $s$, up to
its cardinality.

\begin{lemma}\label{lem:greedy}
Let $B$ be the greedy base of $\cD$. The greedy base of $\cD^s$
is $B\cup H_s$, where $H_s$ consists of the first
$\min\{s,|N\setminus B|\}$ members of $N\setminus B$ in priority order.
\end{lemma}

Adding $s$ unrestricted units preserves the original selection and
admits the first $s$ previously rejected patients in priority order,
or all of them if fewer remain. Thus, the original selection can be
made before $s$ is known.

\begin{lemma}\label{lem:lift}
Let $A\subseteq N$ and let $\cD'$ consist of the sets $I$ and
$I\cup\{a\}$ for $I\in\cD$ and $a\in A$. Then $\cD'$ is a matroid
and its greedy base $B'$ satisfies
$B\subseteq B'$ and $|B'|\le |B|+1$.
\end{lemma}

The lemma shows that adding an outside option with eligibility list
$A$ preserves all previously selected patients and allows the priority
scan to select at most one additional patient.

The last lemma concerns the patients whom a priority scan rejects. The
\emph{dual} of a matroid $\cD$ is the matroid $\cD^*$ whose bases are the
complements of the bases of $\cD$.

\begin{lemma}\label{lem:dual}
Let $B$ be the greedy base of $\cD$. Then $N\setminus B$ is the greedy
base of $\cD^*$ when patients are scanned in reverse priority order.
\end{lemma}

In the exchange problem a group is independent in the dual precisely
when some maximum exchange matching leaves all its members unmatched.
Lemma~\ref{lem:dual} identifies the particular group that reaches
the second stage of sequential priority. In Section~\ref{sec:cost}
we compare it with the group that makes the best use of outside options.

\section{Integrated priority and incentives}\label{sec:integrated}

\begin{theorem}\label{thm:restricted}
For every compatibility graph, eligibility system, and priority order,
the following statements hold under dichotomous preferences.
\begin{enumerate}
\item Every Pareto-efficient outcome matches $\rf(N)$ patients.
\item The integrated recipient set $\opt$ uniquely Gale-dominates
all feasible recipient sets. In particular, $\opt\gale\seq$, and
integrated priority is Pareto efficient and maximizes the transplant count.
\item Let $K\subseteq K'$ with the eligibility lists for $K$ unchanged.
For either recipient rule $X\in\{\opt,\seq\}$,
\[
   X(K)\subseteq X(K'),\qquad
   |X(K')\setminus X(K)|\le |K'\setminus K|.
\]
In particular, $G\subseteq\opt(K)$.
\end{enumerate}
\end{theorem}

All three parts follow from the matroid structure of $\cF$ and hold for
any eligibility lists. Exchange and outside options together behave like a single
resource for which serving one more patient never requires abandoning
someone already served, although it may require rearranging who uses
which channel. This is why all efficient outcomes have the same size,
why respecting priority costs nothing in numbers, and why a new outside option
adds at most one recipient and removes none. Sequential priority is
monotone for a simpler reason. Its first stage ignores outside options, and its
second stage is a priority scan in a matroid.

A patient selected for exchange in the absence of outside options retains access
to a transplant after outside options are added. The patient's role in the
exchange can change. In Example~\ref{ex:star}, patient $2$ must move
from exchange to the outside option for all patients to receive a transplant.
Thus, preserving recipients and preserving a matching are distinct
requirements. 

\begin{proposition}\label{strategy-proofness}
Under dichotomous preferences both procedures are strategy-proof on
the reporting domain of Section~\ref{sec:reports}. If an unserved
patient conceals any combination of exchange edges and outside
eligibilities, the entire recipient set of the corresponding procedure
is unchanged.
\end{proposition}

Concealment by an unserved patient shrinks the feasible set while
leaving the chosen outcome feasible. That outcome therefore remains
optimal. For sequential priority the argument applies separately to
each stage.

\section{When is sequential allocation lossless?}\label{sec:exact}

\subsection{A sufficient condition and its converse}

\begin{theorem}\label{thm:universal}
If $\cO=U_{q,n}$, then $\cF=\cI^q$. A set $X$ can be matched together
if and only if $|X|\le\rho(X)+q$. Every Pareto-efficient outcome under
dichotomous preferences matches $\min\{n,g+q\}$ patients. Moreover,
\[
                  \opt=\seq=G\cup H_q ,
\]
where $H_q$ consists of the first $\min\{q,n-g\}$ patients outside $G$
in priority order. Any exchange matching realizing $G$ can be retained.
\end{theorem}

Under uniformity, any two residual groups of the same size can
use the same number of outside options. A program that knows feasibility
is uniform can therefore commit to the priority exchange before
learning the lists or the effective capacity $q$. Once that information arrives, the
remaining patients are considered in priority order. If the lists
differ, the administrator may need to reassign outside options among
accepted patients, but the exchange matching can stand.

Fix the patient set and outside feasibility $\cO$. We say that exchange-first is
\textbf{lossless in recipients} if $\seq=\opt$ for every compatibility
graph on $N$ and every strict priority order. The two procedures need
not select identical partners or outside options. The distinction is essential
even when eligibility is universal.

\begin{theorem}\label{thm:characterization}
Exchange-first is lossless in recipients if and only if either
\textup{(i)} $\cO$ is uniform or \textup{(ii)} $q=n-1$ and some set
$C$ of $n-1$ patients is a circuit of $\cO$. Condition \textup{(ii)}
is equivalent to $\cO$ being the direct sum of $U_{n-2,n-1}$ on $C$
and a coloop. In particular, uniformity is necessary and sufficient
when $q\le n-2$.
\end{theorem}

When $q\le n-2$, any failure of uniformity can produce a priority
loss. An exchange may cover a patient who could have used an outside
option while leaving a group whose members cannot all use outside
options together. Switching the exchange partner can then serve
everyone above a given priority cutoff.

The exceptional case admits a simple interpretation. One patient can always use an outside option. The remaining \(n-1\) patients can use outside options together in every proper subgroup, but not all at once. Every nonempty exchange covers at least two patients and must therefore reach someone in this group, so the residual set can be served entirely by outside options. For example, one outside option may be reserved for a single patient while \(n-2\) other outside options are open to the remaining \(n-1\) patients.

The necessity argument isolates a minimal group that cannot be served by outside options together with a patient who can use capacity outside that group’s reach. A two-edge exchange graph then forces a priority loss when the exchange is chosen first. The same construction also explains why an exception arises only when too few patients are outside the group to form those two edges.

The characterization can also be read as a statement about information.
Let us call a first stage \textbf{eligibility-blind} if it selects the exchange
matching as a function of the compatibility graph and the priority
order alone. Outside options are then assigned to the remaining patients by the
priority scan of Section~\ref{def:sequential}. Let $\cC$ be a class
of outside feasibility families on $N$ that the program considers
possible. Suppose that $\cC$ includes the family $\{\varnothing\}$, in
which no outside option can be used.

\begin{corollary}\label{cor:blind}
Some eligibility-blind first stage yields the integrated recipient set
for every member of $\cC$, every compatibility graph, and every priority
order if and only if every member of $\cC$ satisfies condition
\textup{(i)} or \textup{(ii)} of Theorem~\ref{thm:characterization}.
The priority exchange is then such a first stage, and every such first
stage covers exactly $G$. In particular, if only the number of
universally accessible outside options is unknown, so that
$\cC=\{U_{s,n}\mid 0\le s\le n\}$, the priority exchange is optimal
whatever that number turns out to be.
\end{corollary}

A program that may end up without outside options must run the exchange as if
there were none. Its first stage is therefore determined before any
information about eligibility arrives. The only question is whether
that choice remains correct once outside options appear, and
Theorem~\ref{thm:characterization} answers it. This is the sense in
which the program can commit before it knows which patients have other
opportunities.

\subsection{Preserving only the number of transplants}

\begin{example}\label{ex:tie}
Add a fourth patient, last in priority, to Example~\ref{ex:star}.
Patient $4$ has no exchange edge. The single outside option is now available to
$1$, $2$, and $4$. The sequential procedure serves $\{1,2,4\}$. The
integrated rule serves $\{1,2,3\}$ by assigning the outside option to $2$.
Both serve three patients. At the cutoff after patient $3$, the
integrated rule serves one more patient.
\end{example}

We say that exchange-first is \emph{lossless in count} if $|\seq|=|\opt|$ for
every graph and priority order. The number of patients left after pairwise exchange has the same
parity as $n$. This observation gives a weaker test for preserving counts.

\Needspace{10\baselineskip}
\begin{theorem}\label{thm:counts}
Exchange-first is lossless in count if and only if
\begin{equation}\label{eq:parity}
 \ro(U)=\min\{|U|,q\}
 \quad\text{for every } U\subseteq N\text{ with }|U|\equiv n\pmod 2 .
\end{equation}
If $n$ and $q$ have the same parity, this is equivalent to uniformity.
If their parities differ, it is equivalent to independence of all
$(q-1)$-sets and rank $q$ for all $(q+1)$-sets, ignoring sizes outside
$[0,n]$.
\end{theorem}

For the count, only groups that pairwise exchange can actually leave
behind matter, and their sizes all have the parity of $n$. The condition
asks the outside options to serve every such group as well as its size and the
capacity $q$ allow. An outside option system may discriminate among groups of the
other parity without affecting any count. When $n$ and $q$ have
different parities, a residual group of exactly $q$ patients never
arises, so some $q$-sets may be infeasible for the outside options at no cost in
numbers.

The outside option system in Example~\ref{ex:tie} is lossless in count for
\emph{every} graph and priority order on those four patients.
Every nonempty even set contains an eligible patient. Yet the graph
in the example shows that the system fails the stronger requirement
in Theorem~\ref{thm:characterization}.

\section{The cost of choosing the exchange first}\label{sec:cost}

For a pool $P\subseteq N$, let $\cB(P)$ denote the bases of the restriction
of $\cI$ to $P$. When $P=N$, these are the patient sets covered by
maximum exchange matchings. At a proper prefix, exchange partners may
lie outside $P$.

\begin{proposition}\label{prop:prefix}
For any $P\subseteq N$,
\begin{equation}\label{eq:base}
  \rf(P)=\rho(P)+\max_{B\in\cB(P)}\ro(P\setminus B).
\end{equation}
For $P=[k]$, the loss at priority cutoff $k$ is
\begin{align}
 \Delta_k
  &=|\opt\cap P|-|\seq\cap P| \notag\\
  &=\rf(P)-\rho(P)-\ro(P\setminus G) \label{eq:gap}\\
  &=\max_{B\in\cB(P)}\ro(P\setminus B)-\ro(P\setminus G). \notag
\end{align}
Thus $\seq=\opt$ if and only if $\Delta_k=0$ for all $k$.
Equality in count requires only $\Delta_n=0$.
\end{proposition}

At cutoff $k$, consider all matchings that cover $\rho([k])$ of the
first $k$ patients. Equation~\eqref{eq:gap} measures how many more
outside options the best such matching leaves usable by the first
$k$ patients than the priority exchange does.

For the full pool, the residual groups left by maximum exchanges
are the bases of the dual matching matroid. Sequential priority
leaves the base selected in reverse priority order
(Lemma~\ref{lem:dual}). An integrated optimum can leave a base of
greatest outside rank by~\eqref{eq:base}. If the second stage uses
all $q$ units of effective capacity, coordination can change who is
served but cannot increase the count.

\subsection{Underdemanded patients}\label{sec:underdemanded}
Section~\ref{sec:exact} fixes the outside system and varies the
graph. Now fix the graph. Following \citet{RSU05}, let $D$ denote
the \emph{underdemanded} patients, those left uncovered by at least
one maximum exchange matching. Thus $N\setminus D$ is the intersection
of all members of $\cB(N)$.

\Needspace{6\baselineskip}
\begin{proposition}\label{prop:underdemanded}
Fix the compatibility graph and the priority order.
\begin{enumerate}
\item The sets $\seq$ and $\opt$ depend on the eligibility lists only
through the sets $N_k\cap D$, $k\in K$.
\item If the restriction of $\cO$ to $D$ is uniform, then $\seq=\opt$.
\end{enumerate}
\end{proposition}

Outside options matter only through the patients whom an exchange can leave
behind. Whichever matching covers as many patients as possible above a
priority cutoff, the patients it leaves over are underdemanded. A
patient outside $D$ is never among them, so the comparison between the
two procedures never turns on her eligibility. Uniformity is needed
only among underdemanded patients. Theorem~\ref{thm:universal} is the
special case in which it holds on all of $N$.

\begin{proposition}\label{prop:graphs}
For a given compatibility graph the following statements are equivalent.
\begin{enumerate}
\item $\seq=\opt$ for every outside option system and every priority order.
\item $|\seq|=|\opt|$ for every outside option system and every priority order.
\item A single matching covers every patient who has at least one
compatible partner.
\item No patient with a compatible partner belongs to $D$.
\end{enumerate}
If these statements fail, the sequential procedure serves fewer
patients than the integrated one for some priority order even with a
single outside option and a single eligible patient.
\end{proposition}

Commitment is safe against every conceivable outside option system only when
exchange involves no choice about whom to cover. As soon as two maximum
matchings cover different patients, one of them covers a patient $u$
whom the other leaves out. An outside option for which only $u$ is eligible is
wasted if the priority exchange covers $u$ and is used if the exchange
is rearranged. In contrast with Section~\ref{sec:exact}, there is no
difference here between preserving recipients and preserving counts.

In the 100-pair pools of Section~\ref{sec:numerical}, about 80 patients
on average are underdemanded. \citet{RSU07} identify the pair types
that are underdemanded in large pools. To compare recipient sets, a program need only learn the
eligibility of patients in $D$.

\Needspace{10\baselineskip}
\subsection{A sharp guarantee}

\begin{theorem}\label{thm:bound}
For every instance,
\begin{equation}\label{eq:bound}
 0\le |\opt|-|\seq|
 \le \min\{g/2,\ q-\ro(N\setminus G)\},
 \qquad
 |\seq|\ge \tfrac23|\opt|.
\end{equation}
The factor $2/3$ is sharp. The absolute loss can be arbitrarily large.
\end{theorem}

A loss in count requires a shortfall in the outside rank of the
residual group. It can arise even when every patient is individually
eligible. For example, take the graph and priority order of
Example~\ref{ex:tie}, one universal option, and a second option
available only to patient~$2$. Exchanging $1$ and $2$ leaves patients
$3$ and $4$ competing for one option. Exchanging $1$ and $3$ lets
patients $2$ and $4$ use both options.

The exchange side imposes a second limit. No two patients left
unmatched by a maximum exchange can exchange with one another.
Each residual patient newly covered by exchange therefore uses a
distinct edge of the new matching. There are at most $g/2$ such
edges. In particular, coordination can raise a positive sequential
count by at most $50\%$.

The proof yields a guarantee that depends on the instance. Let
$b=\ro(N\setminus G)$ be the number of outside options used in the second stage.
Since no outcome serves more than $n$ patients,
\begin{equation}\label{eq:instance}
 \frac{|\seq|}{|\opt|}\ \ge\
 \frac{g+b}{g+b+\min\{g/2,\ q-b,\ n-g-b\}}
\end{equation}
whenever $|\opt|>0$. With a single outside option the ratio is at least $g/(g+1)$
for $g\ge 2$. Equality in the two-thirds bound with a positive
optimum requires $b=0$ and a gain of $g/2$ transplants.

\begin{remark}\label{rem:outsidefirst}
The order of commitment matters. Suppose outside options are assigned first, by a
priority scan of all patients in $\cO$, and the priority exchange is
then run among the patients without an outside option. An exchange needs both
partners, so a patient removed by an outside option can strand her partner. Let
patients $1$ and $2$ be mutually compatible, let patient $3$ have no
partner, and let one outside option be open to everyone. Outside options first gives the
outside option to patient $1$ and serves no one else, although all three can be
served. This reverse order therefore fails even under universal
eligibility, where exchange-first is lossless. Its guarantee is
one-third. To see this, let $e$ be the number of exchanges in an
integrated outcome, so that $|\opt|\le 2e+q$. Outside options first matches $q$
patients through outside options, and their removal destroys at most $q$ of the
$e$ exchanges. It therefore matches at least $q+2\max\{e-q,0\}$
patients, which is at least $(2e+q)/3$.
\end{remark}

\section{Transplant routes and implementation}\label{sec:extensions}

\subsection{When patients prefer exchange}\label{sec:welfare}\label{rem:dich}
Suppose all patients have the following ranking of transplant routes.
\begin{equation}\label{eq:preferences}
  \text{exchange}\ \succ\ \text{outside transplant}\ \succ\
  \text{no transplant}.
\end{equation}
Patients are indifferent among donors within the same route and among
eligible outside options. The ranking captures a possible preference for avoiding
treatment or waiting for a future organ. It is important to note that we impose it as a common ranking to isolate the effect of the route. Other settings may call for a different ranking \citep{Yilmaz11,AK20,Kratz24}.

Our earlier statements about transplant counts and recipient sets continue to hold. Pareto efficiency now depends on the assignment of routes.
For an outcome, let us write $E=M_\mu$ and $S=S_\sigma$.

\begin{proposition}\label{prop:routes}
Under the strict route preferences~\eqref{eq:preferences}, an outcome is Pareto efficient if and
only if
\[
                |E|=g,\qquad |S|=\ro(N\setminus E).
\]
Consequently, sequential priority is Pareto efficient. Integrated
priority has a Pareto-efficient implementation that first selects
$\opt$ and then maximizes the number of exchange recipients among
its realizations.
\end{proposition}

When patients prefer exchange, places in an exchange are the scarce and
preferred good. An efficient outcome must fill as many of them as the
graph permits, because a smaller exchange can always be enlarged without
moving any participant to a worse route. Given the exchange, it must
waste no usable outside option. Nothing in these two requirements fixes which
maximum exchange is chosen, and that choice determines how many outside options
the remaining patients can use.

Thus Pareto-efficient outcomes can have different transplant counts.
In Example~\ref{ex:star}, the exchange between $1$ and $2$ is efficient
even with the outside option available. Matching patient $3$ would require
moving patient $2$ to a less preferred route. The coordinated allocation
is efficient as well. The refinement in Proposition~\ref{prop:routes}
also resolves a separate ambiguity. When outside options alone suffice for all
patients, an integrated rule concerned only with recipients could
ignore a feasible exchange that both participants prefer.

\subsection{Incentives and the value of a guarantee}\label{sec:limits}

A rule is \textbf{welfare-monotone} if adding one outside option with any eligibility list, holding the rest of the market fixed, leaves every patient weakly better off. A rule \textbf{guarantees a fraction} $\alpha$ of the maximum
if its transplant count is at least $\alpha\rf(N)$ on every instance.
For the integrated refinement below, order outcomes first by the
priority vector of recipients, next by exchange count, and finally by
a fixed, report-independent order.

\begin{theorem}\label{thm:limits}
Under the strict preferences~\eqref{eq:preferences}, the following statements hold.
\begin{enumerate}
\item The sequential priority rule is strategy-proof and welfare-monotone.
\item If outside eligibility is verifiable, the refined integrated
rule is strategy-proof.
\item Over the unrestricted domain of markets, the best worst-case
guarantee for a deterministic rule is $2/3$ under either of two
requirements imposed separately. The first rules out gains from
concealing one's outside eligibility. The second requires welfare
monotonicity. Sequential priority attains the bound under both.
\end{enumerate}
\end{theorem}

The upper bound applies to rules that need not follow the given
priority order. A different fixed order can improve on the given
exchange in a particular market. For example, placing patient~$3$
ahead of patient~$2$ in Example~\ref{ex:star} allows exchange-first
to serve everyone there. The proof of Theorem~\ref{thm:limits} instead
chooses the eligibility list after identifying the leaf the rule
selects when no outside transplant is possible.

For integrated priority the incentive problem can be identified
patient by patient. Suppose that $i\in G$ receives an outside
transplant. If she conceals all her eligibility, the exchange graph
and $G$ are unchanged. Theorem~\ref{thm:restricted}(iii), applied
to the reported market, still ensures $i\in\opt$. Her only remaining
route is exchange, which she strictly prefers. More generally, any
deterministic rule that always serves $G$ and prevents this deviation
must keep every member of $G$ in exchange. It can therefore serve at
most $g+\ro(N\setminus G)$ patients in each market.

\paragraph{How many patients must change routes?}
By Proposition~\ref{prop:routes}, the integrated set $\opt$ has
realizations with $g$ exchange recipients. Denote by $\sigma$ the
minimum number of members of $G$ who must receive an outside option
in any such realization. We call $\sigma$ the \emph{route-switch number}. Since $G\subseteq\opt$, every patient
counted by $\sigma$ keeps a transplant but loses her preferred route.
Call a member of $\opt\setminus\seq$ an \emph{entrant}. The number
of entrants can exceed the net gain in the transplant count.

\Needspace{12\baselineskip}
\begin{proposition}\label{prop:switch}
For every instance,
\begin{equation}\label{eq:switches}
   \sigma \ \ge\ |\opt\setminus\seq|
     \ \ge\ \max_{1\le k\le n}\Delta_k
     \ \ge\ |\opt|-|\seq|.
\end{equation}
Moreover, $\sigma=0$ if and only if $\opt=\seq$.

If all outside options have a common eligibility list, the first two
inequalities in~\eqref{eq:switches} are equalities. Every entrant is
ineligible and outranks every patient in $\seq\setminus\opt$. If all
eligible patients also precede all ineligible patients, then
$\seq\subseteq\opt$ and all four quantities are equal.
\end{proposition}

In Example~\ref{ex:tie}, the count gain is zero, yet patient~$3$ enters
and patient~$2$ must switch routes. With a common list, one switch
per entrant always suffices. Indeed, if a new exchange participant
could use an outside option, we could give her the slot of a patient
who left exchange and restore that patient's preferred route. The
proof formalizes this argument using exchange of matroid bases. With
different lists a slot may have no such substitute.

\Needspace{6\baselineskip}
\begin{example}\label{ex:cascade}
Consider $m$ disjoint groups of three patients. In group $i$ the only
edges are $\{z_i,r_i\}$ and $\{z_i,v_i\}$, and $r_i$ precedes $v_i$.
Option 1 is available only to $r_1$. Option $i$, for $2\le i\le m$,
is available to $r_i$ and $v_{i-1}$. Sequential priority exchanges
each $z_i$ with $r_i$ and serves $v_1,\ldots,v_{m-1}$ outside. Only
$v_m$ remains unserved.

All patients can be served by exchanging each $z_i$ with $v_i$ and
assigning option $i$ to $r_i$. To serve everyone, $v_m$ must exchange.
This forces $r_m$ to use option $m$, so $v_{m-1}$ must exchange as
well when $m\ge2$. Continuing backwards forces all $m$ switches.
Thus $|\opt\setminus\seq|=1$ while $\sigma=m$, even though the
eligibility lists are disjoint.
\end{example}

\paragraph{Which exchange decisions must be fixed?}
The welfare requirement also restricts the form of an efficient rule.

\begin{proposition}\label{prop:invariance}
Under the strict route preferences~\eqref{eq:preferences}, let a deterministic rule be Pareto efficient and welfare-monotone. For every compatibility graph and priority order, the rule selects the same set of exchange recipients $E_0$ for every outside option system, and it serves $g+\ro(N\setminus E_0)$ patients.
\end{proposition}

Welfare monotonicity fixes the set of exchange recipients. Partners
may vary with the outside system, and the rule can choose among
different maximum outside assignments. In particular, if it respects
priority in the absence of outside options, then $E_0=G$ and its
transplant count coincides with that of sequential priority in every
market. This is a pointwise implication of efficiency and welfare
monotonicity. The worst-case bound in Theorem~\ref{thm:limits}
requires no efficiency assumption.

The direction of the route preference matters for all of these conclusions.

\begin{example}\label{ex:reverse}
Reverse the first two terms of~\eqref{eq:preferences} in Example~\ref{ex:star}, so that every patient prefers an outside transplant to exchange. Under truthful reports, exchange-first matches pairs $1$ and $2$, and patient $2$ receives her less preferred route. If patient $2$ conceals her exchange edge with patient $1$, the priority exchange matches pairs $1$ and $3$, patient $2$ is the only patient left over, and the second stage assigns her the outside option. The concealment is profitable. Integrated priority assigns patient $2$ the outside option under truthful reports.
\end{example}

With the reversed ranking the sequential rule is no longer strategy-proof, and the patient whom coordination moves gains from the move. The conflict between transplant counts and patient welfare in Theorem~\ref{thm:limits} therefore rests on the assumption that the outside route is the less attractive one. Section~\ref{sec:policy} discusses the channels for which that assumption is plausible.

\subsection{Lotteries}\label{sec:lotteries}

A \emph{random rule} assigns a lottery over feasible outcomes to
each market. It guarantees a fraction $\alpha$ \emph{in expectation}
if its expected transplant count is at least $\alpha\rf(N)$ in
every market. We call a random rule \emph{ex post efficient} if
all outcomes in its support are Pareto efficient.

Under the common ranking~\eqref{eq:preferences}, one lottery weakly
dominates another for a patient in the sense of first-order stochastic
dominance if it gives her both a weakly higher probability of exchange
and a weakly higher probability of receiving any transplant. These two
inequalities are equivalent to a weakly higher expected utility for
every utility function representing the ranking.

A rule is \emph{sd-strategy-proof in eligibility} if the lottery from
truthful reporting weakly dominates, for each patient, the lottery
she obtains by concealing any subset of her outside eligibilities.
It is \emph{sd-welfare-monotone} if adding one outside option, with
the rest of the market held fixed, gives every patient a weakly
better lottery. Under \emph{uniform random priority} the program
draws one of the $n!$ orders with equal probability, independently
of reports, and uses that same order in both stages of the sequential
procedure.

\Needspace{12\baselineskip}
\begin{proposition}\label{prop:lotteries}
Under the strict route preferences~\eqref{eq:preferences}, the
following statements hold.
\begin{enumerate}
\item Every sd-welfare-monotone rule has an expected guarantee of
at most $7/9$, whether or not it is ex post efficient.
\item Every rule that is sd-strategy-proof in eligibility has an
expected guarantee of at most $9/11$. If the rule is also ex post
efficient, this upper bound falls to $7/9$.
\item Uniform random priority is sd-welfare-monotone,
sd-strategy-proof in eligibility, and ex post efficient.
\end{enumerate}
\end{proposition}

Part~(i) compares three markets on the same triangle of mutually
compatible patients. In each market a different patient has a private
outside option. To serve the other two patients often enough, the
rule must give them high exchange probabilities. Adding the two
remaining private options leads from each of the three markets to
the same market. Monotonicity carries all three pairs of probability
requirements into that market, where only two patients can exchange.
This argument uses no restriction on which outcomes may receive
positive probability. Concealment of one's own eligibility does not
allow the same comparisons across markets.

\begin{corollary}\label{cor:marginals}
Under the strict route preferences~\eqref{eq:preferences}, let a
random rule be sd-welfare-monotone and ex post efficient. For every
compatibility graph and fixed priority information, each patient's
probability of exchanging is the same for every outside option system.
\end{corollary}

This is the lottery counterpart of Proposition~\ref{prop:invariance}.
The conclusion fixes individual exchange probabilities. It permits
changes in the joint distribution of exchange partners.
The next theorem establishes that a single uniform draw of the
priority order suffices to attain the upper bound.

\Needspace{10\baselineskip}
\begin{theorem}\label{thm:random}
For every compatibility graph and every outside eligibility system,
uniform random priority satisfies
\begin{equation}\label{eq:random}
             \mathbb E\,|\seq|\ \ge\ \frac{7}{9}\,\rf(N).
\end{equation}
The factor $7/9$ is sharp. Under~\eqref{eq:preferences}, it is the
best possible expected guarantee among sd-welfare-monotone rules and
also among ex post efficient rules that are sd-strategy-proof in
eligibility. Uniform random priority attains it under both protections
simultaneously.
\end{theorem}

To see where equality arises, let the three patients be mutually
compatible and let a single outside option be available to only one
patient. Under uniform random priority each patient is last with
probability $1/3$. The outside option is used precisely when the
eligible patient is last. The expected count is $2+1/3$ out of a
possible three, giving $7/9$.

Why can no larger market do worse? Fix a maximum exchange that leaves
a jointly feasible set of $h=\rf(N)-g$ patients for outside options.
Only members of this set drawn into the random exchange can contribute
to the loss. The proof uses the component representation of
\citet[Section~3.4]{RSU05}. In each underdemanded component, all
patients except possibly the last in priority exchange. Which
components also cover their last patient is determined by a priority
scan on components. We pair each component covered in full only by the random
exchange with a distinct component covered in full only by the fixed
exchange. The critical priority for a component to be selected
bounds the loss attributable to its partner. The resulting expected
loss is at most $2(g+h)/9$.

\begin{remark}\label{rem:eligibility}
Under sd-strategy-proofness in eligibility alone, without ex post
efficiency, the optimal expected guarantee over all markets lies
between $7/9$ and $9/11$. The triangle by itself cannot narrow this
interval. To see this, restrict the domain to the complete graph
on three patients with arbitrary outside systems, and let $d$ count
patients eligible for at least one option. At $d=0$, exchange a
uniformly chosen pair with probability $9/11$ and otherwise serve
no one. At $d=1,2,3$, always exchange one pair, with individual
exchange probabilities, eligible patients listed first, given by
\[
  (6,8,8)/11,\qquad (8,8,6)/11,\qquad (2/3,2/3,2/3),
\]
respectively. Omit each patient from exchange with the complementary
probability and serve the omitted patient outside whenever eligible.
Every eligible patient is served with certainty. Concealing all her
eligibility gives her exchange probability $6/11$, $8/11$, or $6/11$,
respectively, and concealing only part while remaining eligible
changes neither probability. Thus the rule satisfies the incentive
requirement. The four expected counts are $18/11$, $27/11$, $28/11$,
and $3$, for optima of $2,3,3,3$. Attaining $9/11$ on this restricted
domain leaves the optimal guarantee on general graphs unresolved.
\end{remark}

\subsection{Computing the assignments}\label{sec:algorithm}
The augmented graph in Lemma~\ref{lem:union} gives a direct
implementation. Assign patient $i$ the integer weight $w_i=n-i+1$.
Assign exchange edge $\{i,j\}$ weight $w_i+w_j$ and outside option edge
$\{i,k\}$ weight $w_i$. The weight of a matching is
\begin{equation}\label{eq:weights}
 \sum_{i\in T} w_i=\sum_{h=1}^n |T\cap[h]|.
\end{equation}
A maximum-weight matching therefore has recipient set $\opt$.
Indeed, Gale dominance implies a weak inequality in every summand
and a strict inequality in at least one for any other set. This
argument works with linearly decreasing weights because the integrated
optimum simultaneously attains all prefix ranks.

To implement Proposition~\ref{prop:routes}, multiply every edge weight
by $n+1$ and add two to each exchange edge. This adds the number of
exchange recipients to the objective. A one-unit improvement in the
original weight dominates every possible change in the added term.
A fixed edge order resolves remaining ties, for example by successively
including an edge whenever it is compatible with an optimal completion.
This requires at most one additional constrained matching test per
edge. Maximum-weight matching on a general graph is \textit{polynomial-time
solvable} \citep{Edmonds65}. The sequential rule uses the same weights
first on the exchange graph and then on the residual bipartite graph.
Comparing the two sorted recipient lists yields every $\Delta_k$ in
one scan.

For a common eligibility list, Proposition~\ref{prop:switch} gives
$\sigma$ directly from the two recipient sets. For arbitrary lists,
one further maximum-weight matching suffices. Restrict the augmented
graph to $\opt$ and the outside options. Choose
weights that lexicographically maximize the number of patients covered,
then the number of exchange recipients, and then the number of exchange
recipients who belong to $G$. The first two objectives reach $|\opt|$
and $g$ by Proposition~\ref{prop:routes}, and $\sigma$ equals $g$ minus
the value of the third. Appendix~\ref{app:simulation} gives the weights.

\Needspace{8\baselineskip}
\subsection{A numerical illustration}\label{sec:numerical}

To get a sense of magnitudes, we simulate 5,000 independent pools of 20 incompatible patient-donor pairs, adapting Model~1 of \citet{AshlagiRoth21} with one unrelated donor and no spouse adjustment.\footnote{The original simulations were run in Claude using the Fable 5.2 model.} Each pool gets a random priority order drawn independently of its medical characteristics. Holding that order and the exchange graph fixed, we evaluate four specifications of two outside options; full design and replication details appear in Appendix~\ref{app:simulation}.

In the \emph{universal} specification, both outside options are open to everyone. In the two \emph{common-list} specifications, both options share the same eligible set, with each patient qualifying independently with probability $0.50$ or $0.10$. In the \emph{donor-specific} specification, eligibility for each outside option is determined by compatibility with its own separately drawn nondirected donor, who can serve at most one patient.

\begin{table}[htbp]
\centering
\caption{Transplants and priority differences in simulated pools}
\label{tab:sim}
\small
\setlength{\tabcolsep}{5.4pt}
\begin{tabular}{@{}lrrrrrr@{}}
\toprule
 & \multicolumn{2}{c}{Mean transplants} & \multicolumn{2}{c}{Count gain}
 & \multicolumn{2}{c}{Share of pools (\%)}\\
\cmidrule(lr){2-3}\cmidrule(lr){4-5}\cmidrule(l){6-7}
Eligibility & Sequential & Integrated & Mean & MCSE & More & Same count,\\
            &            &            &      &      & served & different set\\
\midrule
Universal            & 6.3436 & 6.3436 & 0.0000 & 0.0000 & 0.00 & 0.00\\
Common list, 50\%    & 6.3410 & 6.3424 & 0.0014 & 0.0005 & 0.14 & 6.78\\
Common list, 10\%    & 5.6074 & 5.6740 & 0.0666 & 0.0036 & 6.52 & 2.50\\
Donor-specific       & 5.8890 & 5.9088 & 0.0198 & 0.0020 & 1.96 & 2.32\\
\bottomrule
\end{tabular}
\par\smallskip
\begin{minipage}{\linewidth}
\footnotesize
\emph{Notes.} Exchange alone serves 4.3436 patients on average. The
gain is the integrated count less the sequential count within a pool.
MCSE is the Monte Carlo standard error of its mean. The last two
columns report disjoint events as percentages of all 5,000 pools.
\end{minipage}
\end{table}

Table~\ref{tab:sim} keeps count gains separate from shifts in who gets transplanted. Under the $50\%$ common list, coordination adds a transplant in just 7 of 5,000 pools, yet changes the recipient set without altering the count in 339 pools. Tightening the list to $10\%$ pushes the count gains up to 326 pools: with fewer eligible patients to go around, an early exchange is much more likely to pull in someone the outside administrator cannot replace.

Because those pools are small and have only two outside options, Table~\ref{tab:large} scales things up to 1,000 pools of 100 pairs with ten outside options, solved via the maximum-weight formulation in Section~\ref{sec:algorithm}. Alongside the three restricted designs above, we add a \emph{sensitized-list} design that reserves all outside options for highly sensitized patients ($\text{PRA} \ge 0.87$), mimicking a targeted treatment program. Each design is evaluated under both a random priority order and an order ranking patients by decreasing PRA, with ties broken by the random order. We also track how often the sequential second stage leaves a usable outside option idle, and how often coordination recovers at least one extra transplant in those pools. By Theorem~\ref{thm:bound}, a count gain cannot happen without an idle outside option.

The comparison between the two priority orders is paired. Each pool, including its compatibility graph and its eligibility lists, is drawn once, and the two orders are applied to that same pool. The number of exchange recipients $g$ does not depend on the priority order, and by Theorem~\ref{thm:restricted} neither does the integrated count. Both therefore agree across the two panels in every pool, which the code verifies pool by pool. Only the sequential outcome and the identities of the recipients can differ, so every difference between the panels is attributable to the priority order.

\begin{table}[htbp]
\centering
\caption{Pools of 100 pairs with ten outside options}
\label{tab:large}
\footnotesize
\setlength{\tabcolsep}{2.6pt}
\begin{tabular}{@{}lrrrrrrr@{}}
\toprule
 & \multicolumn{2}{c}{Mean transplants} & \multicolumn{1}{c}{Count gain}
 & \multicolumn{4}{c}{Share of pools (\%)}\\
\cmidrule(lr){2-3}\cmidrule(lr){4-4}\cmidrule(l){5-8}
Eligibility & Sequential & Integrated & Mean (MCSE) & More & Same count, & Idle & Recovered\\
            &            &            &             & served & different set & option & if idle\\
\midrule
\multicolumn{8}{@{}l}{\emph{Random priority}}\\
Common list, 50\%    & 44.276 & 44.276 & 0.000 (0.000) &  0.0 & 74.2 &  0.0 & --\\
Common list, 10\%    & 40.692 & 41.743 & 1.051 (0.033) & 63.4 &  8.0 & 82.3 & 77.0\\
Donor-specific       & 42.931 & 43.057 & 0.126 (0.011) & 12.0 & 19.7 & 58.0 & 20.7\\
Sensitized list      & 44.276 & 44.276 & 0.000 (0.000) &  0.0 & 23.9 &  0.0 & --\\
\addlinespace
\multicolumn{8}{@{}l}{\emph{Priority by sensitization}}\\
Common list, 50\%    & 44.276 & 44.276 & 0.000 (0.000) &  0.0 & 17.7 &  0.0 & --\\
Common list, 10\%    & 40.658 & 41.743 & 1.085 (0.033) & 65.8 &  7.0 & 84.9 & 77.5\\
Donor-specific       & 42.839 & 43.057 & 0.218 (0.015) & 19.6 & 25.2 & 62.1 & 31.6\\
Sensitized list      & 44.275 & 44.276 & 0.001 (0.001) &  0.1 &  0.0 &  0.1 & 100.0\\
\bottomrule
\end{tabular}
\par\smallskip
\begin{minipage}{\linewidth}
\footnotesize
\emph{Notes.} 1,000 pools. Each pool is drawn once, and the two panels
apply the two priority orders to the same pairs, compatibility graphs,
and eligibility lists. Exchange alone serves 34.276 patients on average
under either order, and the integrated counts coincide pool by pool.
Columns are defined as in Table~\ref{tab:sim}. An outside option is idle
if the sequential second stage uses fewer than $q$ outside options. The
last entry of the final column refers to a single pool.
\end{minipage}
\end{table}

Under random priorities and the $10\%$ common list, the second
stage leaves capacity idle in $82.3\%$ of pools. Coordination raises
the count in $77.0\%$ of those pools. Across all pools the mean gain
is $1.051$ transplants, or $2.6\%$ of the sequential mean. With the
$50\%$ common list, the two counts agree in every pool, yet the
recipient sets differ in $74.2\%$ of them.

The sensitized list illustrates the last part of
Proposition~\ref{prop:switch}. With priority by sensitization every
eligible patient precedes every ineligible patient. Hence the
integrated rule retains all sequential recipients in every pool.
Equal-count disagreements are impossible. The frequency of gains
in count depends on the pool. Here the procedures serve identical
sets in 999 pools, and in the remaining pool coordination adds one
recipient at the cost of one switch. With random priorities the same
eligibility lists yield equal counts but different recipients in
$23.9\%$ of pools.

The paired design also identifies effects of priority when eligibility
is independent of sensitization. Under the $50\%$ common list,
ranking by sensitization reduces the share of pools with different
recipients from $74.2\%$ to $17.7\%$. Under donor-specific eligibility,
the sequential rule serves $0.092$ fewer patients per pool under
priority by sensitization (paired MCSE $0.013$), raising the mean
gain from $0.126$ to $0.218$. Under the $10\%$ common list the
corresponding difference is $0.034$ (paired MCSE $0.027$).

\begin{table}[htbp]
\centering
\caption{Magnitude of the differences in recipients and routes}
\label{tab:magnitudes}
\footnotesize
\setlength{\tabcolsep}{2.2pt}
\begin{tabular*}{\linewidth}{@{\extracolsep{\fill}}lrrrrrrrrr@{}}
\toprule
 & \multicolumn{6}{c}{Same count, different set} & \multicolumn{2}{c}{Count gain} & \multicolumn{1}{c}{All pools}\\
\cmidrule(lr){2-7}\cmidrule(lr){8-9}\cmidrule(l){10-10}
Eligibility & Pools & Replaced & One & Max & First & Route & Gain & Route & Route\\
            &       &          & (\%) & gap & cutoff & switches &  & switches & switches\\
\midrule
\multicolumn{10}{@{}l}{\emph{20 pairs, two outside options, random priority (5,000 pools)}}\\
Common list, 50\%    & 339 & 1.03 &  97.3 & 1.03 &  6 & 1.03 & 1.00 & 1.00 & 0.071\\
Common list, 10\%    & 125 & 1.00 & 100.0 & 1.00 &  8 & 1.00 & 1.02 & 1.03 & 0.092\\
Donor-specific       & 116 & 1.00 & 100.0 & 1.00 &  7 & 1.00 & 1.01 & 1.04 & 0.044\\
\addlinespace
\multicolumn{10}{@{}l}{\emph{100 pairs, ten outside options, random priority (1,000 pools)}}\\
Common list, 50\%    & 742 & 1.69 &  50.1 & 1.69 & 19 & 1.69 & --   & --   & 1.251\\
Common list, 10\%    &  80 & 1.40 &  66.2 & 1.40 & 44 & 1.40 & 1.66 & 1.71 & 1.196\\
Donor-specific       & 197 & 1.12 &  88.3 & 1.09 & 26 & 1.14 & 1.05 & 1.21 & 0.369\\
Sensitized list      & 239 & 1.15 &  85.4 & 1.15 & 25 & 1.15 & --   & --   & 0.274\\
\addlinespace
\multicolumn{10}{@{}l}{\emph{100 pairs, ten outside options, priority by sensitization (same pools)}}\\
Common list, 50\%    & 177 & 1.27 &  76.3 & 1.27 & 34 & 1.27 & --   & --   & 0.225\\
Common list, 10\%    &  70 & 1.46 &  58.6 & 1.46 & 54 & 1.46 & 1.65 & 1.71 & 1.226\\
Donor-specific       & 252 & 1.16 &  85.3 & 1.11 & 44 & 1.19 & 1.11 & 1.42 & 0.577\\
Sensitized list      &   0 & --   & --    & --   & -- & --   & 1.00 & 1.00 & 0.001\\
\bottomrule
\end{tabular*}
\par\smallskip
\begin{minipage}{\linewidth}
\footnotesize
\emph{Notes.} The first block of columns refers to pools in which the two
rules serve the same number of patients but different sets, and the
second to pools with a count gain. Replaced is $|\opt\setminus\seq|$,
One is the share of pools in which it equals one, and Max gap is
$\max_k\Delta_k$. First cutoff is the median priority position, counted
from the top, of the highest-priority patient in $\opt\setminus\seq$,
which is the first cutoff $k$ with $\Delta_k>0$. Route switches is the
number $\sigma$ of Proposition~\ref{prop:switch}. Gain is
$|\opt|-|\seq|$. All entries other than Pools, One, and First cutoff are
means. The universal design is omitted because the two rules always
coincide.
\end{minipage}
\end{table}

Table~\ref{tab:magnitudes} distinguishes changes in the recipient
set from changes in patients' routes. Consider first pools with
equal counts but different recipients. In the 20-pair pools nearly
every such disagreement is a single substitution. In the 100-pair
pools under the $50\%$ common list and random priority, the mean
number of entrants is $1.69$, with a single entrant in $50.1\%$ of
these pools and a maximum of five. The highest-ranked
entrant is nineteenth in the median pool and among the first $26$
patients in three-quarters of these pools.

For the common lists, the equality of the Replaced, Max gap, and
Route switches columns follows from Proposition~\ref{prop:switch}
in each pool. In particular, with the $50\%$ common list and random
priority, implementing integrated priority requires $1.251$ switches
per pool on average while adding no transplants. With the $10\%$
common list, conditional on a count gain, there are $1.71$ entrants
and $1.66$ additional transplants on average. The difference counts
the patients displaced from the sequential recipient set. In contrast,
with donor-specific eligibility and random priority, the corresponding
means in the equal-count disagreement group are $1.12$ entrants,
a maximum gap of $1.09$, and $1.14$ switches. All three measures
can differ when outside options have distinct lists.

The simulated frequencies reflect the specified pool composition
and eligibility processes. The identities and inequalities in
Proposition~\ref{prop:switch} apply to every realization. The
expected guarantee in Theorem~\ref{thm:random} averages over orders
for each fixed market, whereas the random-priority panels draw one
order for each simulated market.
\section{Policy implications and scope}\label{sec:policy}

A program weighing coordination can begin with the eligibility of
patients whom some maximum exchange leaves out
(Proposition~\ref{prop:underdemanded}). It should compare the gain
in transplants with the number of patients who must give up an exchange.
With a common list and eligible patients first in priority, each
additional transplant costs one switch. With distinct lists, even one
additional transplant can require many switches (Example~\ref{ex:cascade}).

Exchange-first protects patients who prefer exchange when an option
is added. Its $2/3$ guarantee rises to $7/9$ in expectation under a
uniform draw over all patients. Randomly breaking ties within medical
priority classes alone does not justify the latter guarantee.
Verification of outside eligibility rules out profitable concealment
under integrated priority, but the patient may still lose her preferred
route. A program might be able to verify medical suitability while
a patient's willingness to undergo treatment or wait for an organ
remains private.

A nondirected donor may arrive after the program commits to an
exchange. A patient may prefer a direct donation that spares her
own donor surgery. With this preference, exchange-first can invite
concealment of an exchange edge (Example~\ref{ex:reverse}).

In list exchange, the program can in principle establish eligibility
and willingness to trade a donation for waiting-list priority before
choosing an exchange \citep{RSU04}. A patient may nevertheless prefer
an immediate living-donor transplant to a contingent claim on a future
organ \citep{RSU04,Yilmaz11}. Treating that claim as a transplant
assumes credible future delivery and abstracts from waiting time,
organ quality, uncertainty, and effects on other waiting-list patients.

Treatment enabling a patient to receive her own donor's kidney
illustrates both reasons to commit early. The program may have to
choose exchanges before learning whether treatment succeeds, and
patients may prefer exchange to avoid treatment \citep{AK20}. If
treatment also creates new exchange opportunities, the compatibility
graph itself depends on the allocation.

Finally, each outside option here serves one patient. Nondirected
donors can also initiate chains serving several patients \citep{Rees09},
as in the \citet{OPTN17} proposal and Italy's DEC-K program
\citep{DiBella26}. Longer chains and larger cycles can break the
matroid structure behind our guarantees \citep{RSU07,Kratz24}.

\clearpage
\appendix

\section{Proofs}\label{app:proofs}

\begin{proof}[Proof of Lemma~\ref{lem:gale}]
For each independent set $I$ and each $k$, the greedy base satisfies
$|B\cap[k]|=r([k])\ge |I\cap[k]|$. If $I$ also dominates $B$, the
prefix counts are identical. Taking consecutive differences gives
the same membership indicator for every patient.
\end{proof}

\begin{proof}[Proof of Lemma~\ref{lem:union}]
If $X\subseteq T(\mu,\sigma)$, then
$X=(X\cap M_\mu)\cup(X\cap S_\sigma)$, with the two parts in $\cI$
and $\cO$, respectively. Conversely, let $I\in\cI$, $J\in\cO$, and
choose a matching $\mu$ covering $I$. Take an eligible assignment of
$J$ and restrict it to $J\setminus M_\mu$. This gives a feasible
outcome covering $I\cup J$, including any members of $J$ whom $\mu$
already covers. Thus $\cF=\cI\vee\cO$. The matroid union theorem
\citep[Chapter~11]{Oxley11} yields the matroid property and
\eqref{eq:union}.

Every outcome is a matching in the augmented graph, with one edge per
exchange and one edge per outside option assignment. Conversely, any matching
in that graph separates into disjoint edges of those two types. The
patient vertices covered by it are precisely the transplanted set.
Restricting the matching matroid to patient vertices therefore gives
$\cF$.
\end{proof}

\begin{proof}[Proof of Lemma~\ref{lem:elong}]
If $X=I\cup J$ with $I\in\cD$ and $|J|\le s$, then
$|X|\le |I|+|J|\le r(X)+s$. Conversely, if $|X|\le r(X)+s$, take
a base $I$ of the restriction to $X$. The set $J=X\setminus I$ has
size $|X|-r(X)\le s$, proving the union formula. For any $P$ and
$Y\subseteq P$ independent in the union,
$|Y|\le\min\{|P|,r(P)+s\}$. Extend a base of the original restriction
to $P$ by any $\min\{s,|P|-r(P)\}$ other elements of $P$ to attain
this upper bound.
\end{proof}

\begin{proof}[Proof of Lemma~\ref{lem:greedy}]
For a prefix $P=[k]$, the first $s$ rejected elements of the original
greedy scan include exactly $\min\{s,k-r(P)\}$ elements of $P$.
Thus
\[
 |(B\cup H_s)\cap P|
 = r(P)+\min\{s,k-r(P)\}
 = r^s(P).
\]
The candidate is independent by Lemma~\ref{lem:elong} and has the
same prefix counts as the greedy base of the elongation. The two
sets coincide.
\end{proof}

\begin{proof}[Proof of Lemma~\ref{lem:lift}]
Take the union of $\cD$ with the matroid whose independent sets are
$\varnothing$ and the singletons $\{a\}$ for $a\in A$. The resulting
matroid is $\cD'$ and its rank satisfies $r\le r'\le r+1$ pointwise.
In particular $|B'|\le |B|+1$.

Fix $k\in B$ and put $P=[k-1]$. Then $r(P\cup\{k\})=r(P)+1$.
If $r'(P)=r(P)$, the inequality $r'\ge r$ implies
$r'(P\cup\{k\})>r'(P)$. If $r'(P)=r(P)+1$, choose a set realizing
this rank in $P$. Its decomposition must be $I\cup\{a\}$ for a base
$I$ of $\cD$ restricted to $P$ and some $a\in(A\cap P)\setminus I$.
Since $k$ raises the original rank of $P$, $I\cup\{k\}$ is independent
in $\cD$. Otherwise $I$ would be maximal in $P\cup\{k\}$ with the
wrong cardinality. The set $I\cup\{k,a\}$ is independent in $\cD'$
and has size $r(P)+2$. Again $r'(P\cup\{k\})>r'(P)$, so $k\in B'$.
\end{proof}

\begin{proof}[Proof of Lemma~\ref{lem:dual}]
Let $r$ and $r^*$ be the rank functions of $\cD$ and $\cD^*$, so that
$r^*(X)=|X|-r(N)+r(N\setminus X)$ for every $X\subseteq N$
\citep[Chapter~2]{Oxley11}. Write $L_k=\{k+1,\dots,n\}$, so that
$L_{k-1}=L_k\cup\{k\}$ and $N\setminus L_k=[k]$. The reverse scan of
$\cD^*$ reaches patient $k$ after scanning $L_k$ and selects $k$
precisely when $r^*(L_{k-1})>r^*(L_k)$. By the rank formula,
\[
   r^*(L_{k-1})-r^*(L_k)=1-\bigl(r([k])-r([k-1])\bigr).
\]
The right-hand side is positive if and only if $r([k])=r([k-1])$, that
is, if and only if $k\notin B$.
\end{proof}

\begin{proof}[Proof of Theorem~\ref{thm:restricted}]
Under dichotomous preferences a realized set is Pareto efficient
exactly when it is maximal in $\cF$. Indeed, every strict extension
in $\cF$ can be covered by an outcome that improves on the original
one. By Lemma~\ref{lem:union}, all maximal sets are bases of size
$\rf(N)$. The priority mechanism of Section~\ref{sec:priority} selects the greedy base of
$\cF$, which is realizable and uniquely Gale-dominates all realized
sets by Lemma~\ref{lem:gale}. In particular, sequential priority selects
a feasible outcome, so $\opt\gale\seq$.

Suppose a new outside option has eligibility list $A$. The new family consists
of all old sets $F\in\cF$ and their extensions $F\cup\{a\}$ for
$a\in A$. To see this, remove the new outside option from a witnessing assignment,
or use the new outside option for $a$ if $a$ is not already served. Apply
Lemma~\ref{lem:lift} to $\cF$. For sequential priority, $G$ stays
fixed. Apply the same lemma to the outside matroid restricted to
$N\setminus G$, with new list $A\setminus G$. Adding the outside options one
at a time proves both inclusions and bounds. Starting from no outside options
gives $G\subseteq\opt(K)$.
\end{proof}

\begin{proof}[Proof of Proposition~\ref{strategy-proofness}]
For integrated priority, let $i\notin\opt$. Every feasible outcome
after concealment was feasible before it. An outcome realizing $\opt$
uses no edge incident to $i$ and so remains feasible. Shrinking the
set of available recipient vectors while preserving its lexicographic
maximum leaves that maximum unchanged.

For sequential priority an unserved patient belongs to neither $G$
nor $H$. Apply the same argument to the exchange-only problem to
conclude that $G$ is unchanged. On the resulting fixed residual
population the original assignment covering $H$ uses no edge of $i$.
Concealment can only shrink the family of outside option assignments and thus
leaves $H$ unchanged by the same argument. A served patient cannot
strictly improve under dichotomous preferences.
\end{proof}

\begin{proof}[Proof of Theorem~\ref{thm:universal}]
Lemmas~\ref{lem:union} and~\ref{lem:elong} give
$$\cF=\cI^q \text{ and } \rf(P)=\min\{|P|,\rho(P)+q\}.$$ The efficient
count follows from Theorem~\ref{thm:restricted}. Lemma~\ref{lem:greedy}
gives $\opt=G\cup H_q$. Uniformity makes $H_q$ the greedy set of
outside option recipients on $N\setminus G$. It can be assigned with any
matching covering $G$, since a matching covering this base covers
exactly $G$. Thus $\seq=\opt$, and any matching realizing $G$ can
be retained.
\end{proof}

\begin{proof}[Proof of Theorem~\ref{thm:characterization}]
Uniformity suffices by Theorem~\ref{thm:universal}. Now suppose $q=n-1$
and $C$ is a circuit of size $n-1$. Let $y$ be the patient outside $C$.
Since $\ro(C)=n-2<q$, deleting $y$ lowers the rank of $N$. Thus $y$ is
a coloop and belongs to no circuit. Every circuit is then contained in
$C$, and $C$ is the only one because its proper subsets are
independent. With no exchange edges the
two procedures coincide. Otherwise $|G|\ge2$, so $G\cap C\ne\varnothing$.
Then $N\setminus G$ contains no circuit and is independent in $\cO$.
The sequential rule serves everyone and so does integrated priority.

For necessity suppose $\cO$ is nonuniform. Some set of size at most
$q$ is dependent. Choose a circuit $C$ within it. Its rank is
$|C|-1<q$. Hence there is $y\in N\setminus C$ such that
$\ro(C\cup\{y\})=\ro(C)+1$. Fix $x\in C$. Since $C\setminus\{x\}$
is a base of the restriction to $C$,
\begin{equation}\label{eq:witness}
        (C\setminus\{x\})\cup\{y\}\in\cO .
\end{equation}
Indeed, a failure to augment that base by $y$ would make it maximal
in $C\cup\{y\}$ despite the increase in rank.

If there is a $z\notin C\cup\{y\}$, use only the exchange edges
$\{z,x\}$ and $\{z,y\}$. Rank $z$ first, $y$ second, then the members
of $C$ in any order, followed by everyone else. The exchange-only
recipient set is $G=\{z,y\}$. On the prefix $P=C\cup\{z,y\}$ the
second stage serves $\ro(C)=|C|-1$ further patients. Thus
$|\seq\cap P|=|P|-1$. In contrast, exchanging $z$ with $x$ and
using~\eqref{eq:witness} serves every patient in $P$. Integrated
priority attains $|\opt\cap P|=|P|$, contradicting losslessness in
recipients.

If there is no such $z$, then $|C|=n-1$. Nonuniformity excludes
$q=n$, so $q=n-1$. This is condition~(ii).
\end{proof}

\begin{proof}[Proof of Corollary~\ref{cor:blind}]
If no outside option can be used, $\opt=G$. The first stage must therefore select
a matching that covers exactly $G$, for every graph and priority order.
A blind first stage selects the same matching for every member of
$\cC$. Once $G$ is covered, the priority scan yields $\seq$. The
requirement is thus $\seq=\opt$ for every member of $\cC$, every graph,
and every priority order, and Theorem~\ref{thm:characterization}
applies. Every uniform family satisfies condition~(i).
\end{proof}

\begin{proof}[Proof of Theorem~\ref{thm:counts}]
Suppose~\eqref{eq:parity} holds. Every exchange matching covers an
even number of patients, so $U=N\setminus G$ has the same parity
in size as $N$. The second stage serves $\min\{|U|,q\}$ patients.
The total is $\min\{n,g+q\}$, an upper bound for any outcome.

Conversely, suppose the counts always agree. Fix a size
$t\equiv n\pmod 2$ with $1\le t\le n-2$. Consider two $t$-sets
$U=D\cup\{x\}$ and $V=D\cup\{y\}$ differing by one element.
Choose $z\notin U\cup V$. Isolate $D$, join $z$ to $x$ and $y$,
and put the remaining $n-t-2$ vertices into disjoint pairs with one
edge per pair. There are no further edges. Every maximum exchange
uses all the disjoint pairs and exactly one edge at $z$. Giving $y$
priority over $x$ leaves $U$ unmatched, and reversing their priorities
leaves $V$ unmatched. The integrated count is independent of priority
by Theorem~\ref{thm:restricted}. Losslessness in count therefore
requires $\ro(U)=\ro(V)$.

Single-element replacements connect all $t$-sets. Their common rank
equals the largest rank of a $t$-set, namely $\min\{t,q\}$, obtained
by taking part of a base or a superset of one. The cases $t=0,n$
are immediate. This proves~\eqref{eq:parity}. When $q$ has the
parity of $n$, every $q$-set must be independent, which gives
uniformity. With opposite parity, the closest admissible sizes below
and above $q$ are $q-1$ and $q+1$. Heredity and monotonicity of rank
extend the two stated tests to all smaller and larger sizes,
respectively. For $q=0$ the rank is identically zero.
\end{proof}

\begin{proof}[Proof of Proposition~\ref{prop:prefix}]
Fix $P$ and take a maximum-cardinality member $X$ of $\cF$ contained
in $P$. Write $X=I\cup J$ with $I\in\cI$ and $J\in\cO$. Extend
$I$ to a base $B\in\cB(P)$. Since $J\setminus B\in\cO$,
\[
   |X|\le |B|+|J\setminus B|
       \le \rho(P)+\ro(P\setminus B).
\]
Conversely, for each $B\in\cB(P)$, adjoining to $B$ a maximum
independent outside set in $P\setminus B$ gives a member of $\cF$
by Lemma~\ref{lem:union}. This proves~\eqref{eq:base}.

For $P=[k]$, greedy choice in the integrated problem gives
$|\opt\cap P|=\rf(P)$. After the first stage, $G\cap P$ is a base
of the exchange restriction to $P$. The set $P\setminus G$ is a
prefix in the residual order, so the second-stage greedy scan
selects $\ro(P\setminus G)$ of its members. Subtracting the resulting
counts gives~\eqref{eq:gap}. Consecutive prefix differences identify
the recipient set, and the last prefix gives its size.
\end{proof}

\begin{proof}[Proof of Proposition~\ref{prop:underdemanded}]
Each $e\notin D$ lies in every base of $\cI$. We claim that $e$ also
lies in every base of the restriction to any $P$ containing $e$. Let
$B\in\cB(P)$ and extend $B$ to a base $B^+$ of $\cI$. Then $e\in B^+$,
so $B\cup\{e\}\subseteq B^+$ is independent, and maximality of $B$ in
$P$ gives $e\in B$. Hence $P\setminus B\subseteq D$ for every
$P\subseteq N$ and every $B\in\cB(P)$.

By Proposition~\ref{prop:prefix} and its proof, for $P=[k]$,
\[
 |\opt\cap P|=\rho(P)+\max_{B\in\cB(P)}\ro(P\setminus B),
 \qquad
 |\seq\cap P|=\rho(P)+\ro(P\setminus G),
\]
where $G\cap P\in\cB(P)$. The rank $\ro$ is evaluated only at subsets
of $D$, and its values there are determined by the lists $N_k\cap D$.
Since the prefix counts determine the two sets, this proves~(i). For
(ii), all sets $P\setminus B$ with $B\in\cB(P)$ have $|P|-\rho(P)$
members. If the restriction of $\cO$ to $D$ is uniform, they have the
same rank, so $\Delta_k=0$, $\forall k$.
\end{proof}

\begin{proof}[Proof of Proposition~\ref{prop:graphs}]
Let $V$ be the set of patients with at least one compatible partner.
Suppose (iii) holds. Then every subset of $V$ belongs to $\cI$, and no
patient outside $V$ belongs to any member of $\cI$. For each prefix $P$
the only base of the restriction is $P\cap V=P\cap G$, so $\Delta_k=0$
for all $k$ by Proposition~\ref{prop:prefix}. This gives~(i), which
implies~(ii).

Suppose (iv) fails. Some $u\in V$ is left uncovered by a maximum
matching $\mu$. Let $v$ be a partner of $u$. The matching $\mu$ covers
$v$, since it could otherwise be enlarged by the edge $\{u,v\}$.
Replacing the edge of $\mu$ at $v$ by $\{u,v\}$ gives a maximum matching
whose covered set $B'$ contains $u$. Consider a single outside option with
eligibility list $\{u\}$ and a priority order that ranks the members of
$B'$ first. The exchange-only scan accepts every member of the
independent set $B'$, so $G=B'$. Since $u\in G$, no residual patient
can use the outside option and $|\seq|=g$. The matching $\mu$ together with the
outside option for $u$ serves $g+1$ patients. Thus (ii) fails, which also proves
the final claim. Finally, under (iv) every maximum matching covers $V$,
which is~(iii).
\end{proof}

\begin{proof}[Proof of Theorem~\ref{thm:bound}]
Put $U=N\setminus G$ and $b=\ro(U)$. Then $|\seq|=g+b$.
Since no outcome serves more than $g+q$ patients,
$|\opt|-|\seq|\le q-b$. The lower bound follows from
Theorem~\ref{thm:restricted}.

There is no exchange edge within $U$. Otherwise adding it to a
matching realizing $G$ would increase the exchange count. In any
integrated outcome, each exchange edge therefore covers at most
one member of $U$. There are at most $g/2$ exchange edges, and
at most $b$ patients in $U$ can receive outside options. Counting separately
the recipients in $G$ and $U$ gives
\[
        |\opt| \le g+g/2+b
         \le \tfrac32(g+b)=\tfrac32|\seq|.
\]
This proves the other additive bound and the factor guarantee.
Example~\ref{ex:star} gives equality with $g=2$, $b=0$, and $q=1$.
For $m$ disjoint copies, give each copy its own outside option eligible only
for its second patient and retain the local priorities. The two
counts are $2m$ and $3m$, so the loss is $m$.
\end{proof}

\begin{proof}[Proof of Proposition~\ref{prop:routes}]
Suppose $|E|<g$. Extend $E$ to a base $B$ of the exchange matroid.
A matching covering $B$ covers exactly $B$ by maximality. Retain the
former outside option assignments of all patients in $S\setminus B$. Every
patient in $B\setminus E$ strictly improves, whether initially unserved
or assigned an outside option, and everyone else keeps the same route. Thus
efficiency requires $|E|=g$. If $|S|<\ro(N\setminus E)$, augment
$S$ within the outside restriction to $N\setminus E$ and reassign
outside options as needed. The old outside option recipients remain indifferent, and an additional patient is served.

Conversely, assume both equalities hold. A Pareto improvement must
keep every member of $E$ in exchange. Since $|E|=g$, its exchange
set is exactly $E$. It must then preserve all of $S$ on outside options and
add at least one more member of $N\setminus E$ to $S$, contradicting
the second equality. This proves the equivalence. Sequential priority
attains both equalities by construction.

For integrated priority, begin with any realization of $\opt$ and
extend its exchange set to a base $B$ as above. The resulting
recipient set contains $\opt$ and hence equals it by maximality.
Thus an integrated realization with $g$ exchange recipients exists.
Any such realization uses a maximum number of outside options on the residual
set, since otherwise it could serve an additional patient.
\end{proof}

\begin{proof}[Proof of Theorem~\ref{thm:limits}]
\emph{Part (i).} An exchange recipient cannot strictly improve. A
patient outside $G$ cannot alter $G$ by deleting incident exchange
edges because the original exchange matching remains available and
the feasible set shrinks. Eligibility reports have no effect on that
stage. Thus an outside option recipient cannot obtain an exchange by concealment,
and an unserved patient cannot gain an outside option by the second-stage argument
of Proposition~\ref{strategy-proofness}. When the program adds an outside option,
$G$ stays fixed and Lemma~\ref{lem:lift} preserves all second-stage
recipients. No patient's route worsens.

\emph{Part (ii).} Any patient who can strictly improve is outside the
chosen exchange matching. When eligibility is verifiable, that patient
can only delete exchange edges unused by the chosen outcome. The
outcome remains feasible, and the ranking of feasible outcomes is
fixed independently of reports. Hence it continues to be selected.

\emph{Part (iii).} Fix a deterministic rule with a guarantee
$\alpha>2/3$. Consider three patients, a center $z$ and two leaves,
with the two exchange edges from $z$ to the leaves. Fix the priority
order throughout. First consider the incentive requirement. Give
the market one outside option with an empty eligibility list. The maximum count
is two, so the rule must choose an exchange. Denote its selected leaf
by $x$ and the other by $y$. Now let $x$ alone be eligible for that
same outside option. The maximum becomes three and the guarantee requires
strictly more than two transplants. The only way to achieve three is
to exchange $z$ with $y$ and assign $x$ the outside option. In this latter market,
$x$ can hide eligibility, restore the original reported problem, and
obtain the strictly preferred exchange. This violates strategy-proofness.

For welfare monotonicity, instead start from the same graph with no
outside options. Again the rule must choose an exchange with some leaf, denoted
by $x$. Add an outside option eligible only for $x$. The guarantee forces the
rule to move $x$ from exchange to the outside option, reducing her welfare.
The two arguments establish the upper bound separately. Part~(i)
and Theorem~\ref{thm:bound} establish attainability.
\end{proof}

\begin{proof}[Proof of Proposition~\ref{prop:switch}]
By Proposition~\ref{prop:routes}, choose a realization of $\opt$
with exchange set $E$ of size $g$ and outside set $S=\opt\setminus E$
minimizing $|S\cap G|$. Put
\[
   U=N\setminus G,\quad R=G\setminus E,\quad
   V=E\setminus G,\quad Q=S\setminus G .
\]
Since $G\subseteq\opt$ by Theorem~\ref{thm:restricted}(iii), we have
$R=S\cap G$ and $|R|=|V|=\sigma$. Thus $\opt$ is the disjoint union
of $G,V,Q$, whereas $\seq=G\cup H$ with $H$ the greedy base of
$\cO$ on $U$.

\emph{Arbitrary eligibility lists.}
Let $H'$ be the greedy base of $\cO$ on $U\setminus V$ with the
inherited order. Then $H\setminus V\subseteq H'$. Indeed, for any
surviving member of $H$, deleting $V$ only shrinks her predecessor
set. By submodularity of matroid rank, a positive marginal on the
original set stays positive on the smaller set. Also
$|H'|\le |H|$ by monotonicity of rank.

We claim that $Q\subseteq H'$. Hold the exchange set $E$ fixed
and require that all members of $R$ receive outside transplants.
The feasible additional outside sets are exactly the subsets $Z$
of $U\setminus V$ for which $Z\cup R\in\cO$. Since $R$ is independent,
these form the restriction of the contraction $\cO/R$ to $U\setminus V$,
with rank $\ro(Z\cup R)-|R|$ on $Z$. The set $Q$ must be its
greedy base. Otherwise the greedy base would give a lexicographically
better recipient set with the same $E$ and $R$, contradicting
integrated priority. If $i\in Q$ and $P$ is her predecessor set
in $U\setminus V$, then
\[
 \ro(P\cup\{i\})-\ro(P)
 \ \ge\ \ro(P\cup R\cup\{i\})-\ro(P\cup R)=1.
\]
Here the inequality is submodularity and the equality is greedy
selection in the contraction. Thus $i\in H'$, as claimed. It follows
that
\begin{align*}
 |\opt\setminus\seq|
    &=|V\setminus H|+|Q\setminus H|\\
    &\le |V\setminus H|+|H'\setminus H|\\
    &\le |V\setminus H|+|V\cap H|=\sigma,
\end{align*}
where the last inequality uses $H\setminus V\subseteq H'$ and
$|H'|\le |H|$. Each $\Delta_k$ is the number of entrants in $[k]$
less the number of losses there, and $\Delta_n=|\opt|-|\seq|$.
This proves~\eqref{eq:switches}. If $\sigma=0$, the inequalities
give $\opt=\seq$. In the other direction, when the two sets agree,
the sequential outcome realizes $\opt$ with no switches.

\emph{A common eligibility list.}
For each $v\in V$, basis exchange between $E$ and $G$ in $\cI$
gives some $r\in R$ for which
$E'=(E\setminus\{v\})\cup\{r\}$ is an exchange base. A matching
covering $E'$ covers exactly $E'$. If $v$ were eligible, we could
give her the outside option previously assigned to $r$, retaining
all other outside assignments. This would realize $\opt$ with one
fewer switch, a contradiction. Thus every member of $V$ is ineligible.
Deleting $V$ has no effect on the outside scan, so $H'=H$ and
$Q\subseteq H$. We conclude that $\opt\setminus\seq=V$ and that
$|\opt\setminus\seq|=\sigma$.

Take $v\in V$ and $e\in\seq\setminus\opt$. Since $G\subseteq\opt$,
$e$ is a member of $H$ and hence eligible. Use the same exchange base
$E'$ and assign $r$'s former outside option to $e$. The resulting
recipient set is $(\opt\setminus\{v\})\cup\{e\}$. Integrated priority
therefore ranks $v$ above $e$. If $V$ is nonempty, the prefix ending
at its last member contains all entrants and no losses. Its gap is
$|V|$. If $V$ is empty all gaps are zero. Finally, when all eligible
patients precede all ineligible patients, the ordering just established
precludes any loss whenever there is an entrant. With no entrants the
sets already agree. Thus $\seq\subseteq\opt$ and the net gain equals
$|V|$, completing the proof.
\end{proof}

\begin{proof}[Proof of Proposition~\ref{prop:invariance}]
Fix the compatibility graph and the priority order. Without outside
options, Proposition~\ref{prop:routes} implies that the rule selects an
exchange set $E_0$ with $|E_0|=g$. Consider any outside option system in
which the rule selects exchange set $E$, and add one outside option with
an arbitrary eligibility list. Each member of $E$ holds her most
preferred route, so welfare monotonicity keeps her in exchange. The new
exchange set contains $E$ and has $g$ members by
Proposition~\ref{prop:routes}, so it equals $E$. Every outside option
system is obtained from the empty one by adding its outside options one
at a time, so the exchange set is $E_0$ throughout. The count follows
from the second equality in Proposition~\ref{prop:routes}.
\end{proof}

\begin{proof}[Proof of Proposition~\ref{prop:lotteries}]
Fix a rule with expected guarantee $\alpha$. Throughout the proof
there are three mutually compatible patients and we hold any exogenous
priority information fixed.

\emph{Part (i).} For each patient $i$, let $k_i$ be a distinct
outside option available only to $i$. Let $M_i$ be the market with
only $k_i$, and let $M$ contain all three options. Write $p_j(M')$
for patient $j$'s exchange probability in a market $M'$ and $Z(M')$
for the random number of transplants there. Every $M_i$ permits
three transplants. Only $i$ can be served outside in that market, so
\[
 3\alpha\ \le\ \mathbb E\,Z(M_i)
       \ \le\ 1+\sum_{j\ne i}p_j(M_i)
       \ \le\ 1+\sum_{j\ne i}p_j(M).
\]
For the last inequality, add the two other options to $M_i$ one
at a time. Under~\eqref{eq:preferences}, exchange is the best route,
so sd-welfare-monotonicity prevents any patient's exchange probability
from falling at either step. Summing over the three choices of $i$
counts each exchange probability twice. Every feasible outcome in
$M$ has at most two exchange recipients. Hence
\[
             9\alpha\le 3+2\sum_{j=1}^3p_j(M)\le 7 .
\]
This argument does not require ex post efficiency.

\emph{Part (ii).} For the incentive comparison, hold the set of
options fixed. Market $A$ has one
outside option with an empty eligibility list. Let $s$ be the probability that
the rule carries out an exchange in $A$ and $p_i$ the probability that
patient $i$ takes part in it, so that $p_1+p_2+p_3=2s$. Since
$\rf(N)=2$ in $A$, the guarantee requires $s\ge\alpha$. Market $A_i$
differs from $A$ only in that patient $i$ is eligible for the outside option.
Three transplants are possible in $A_i$, and only if the other two
patients exchange and $i$ takes the outside option. Let $a_i$ be the probability
of this outcome. Patient $i$ takes part in an exchange in $A_i$ with
probability at most $1-a_i$, and by concealing her eligibility she
induces market $A$. Strategy-proofness therefore requires
$1-a_i\ge p_i$. The expected count in $A_i$ is at most
$2+a_i\le 3-p_i$, so the guarantee requires $3\alpha\le 3-p_i$ for each
$i$. Choosing $i$ with $p_i\ge 2s/3$ gives
\[
   \alpha\le 1-\frac{2s}{9}\le 1-\frac{2\alpha}{9},
\]
that is, $\alpha\le 9/11$. If every outcome in the support is Pareto
efficient, Proposition~\ref{prop:routes} requires an exchange in $A$
with probability one. Then $s=1$ and $\alpha\le 7/9$.

\emph{Part (iii).} Couple the two markets in each comparison by
using the same uniformly drawn order. Fixing that order, by
Theorem~\ref{thm:limits}(i), each patient weakly prefers the outcome
under truthful reporting to the outcome after concealment, and weakly
prefers the outcome after an outside option is added to the outcome before. These
comparisons hold realization by realization and therefore in the sense
of stochastic dominance. Each realized outcome is Pareto efficient by
Proposition~\ref{prop:routes}.
\end{proof}

\begin{proof}[Proof of Corollary~\ref{cor:marginals}]
Fix the compatibility graph and the priority order, and let $p_i$ be the
probability that patient $i$ receives a transplant through exchange. By
Proposition~\ref{prop:routes}, every outcome in the support has exactly
$g$ exchange recipients, so $\sum_{i\in N}p_i=g$ in every market. When
an outside option is added, sd-welfare-monotonicity requires that no
$p_i$ decrease. Since their sum is unchanged, none increases. Every
outside option system is obtained from the empty one by adding outside
options one at a time.
\end{proof}

\begin{proof}[Proof of Theorem~\ref{thm:random}]
\emph{Step 1. Reduce the loss to a fixed set of patients.}
Let $h=\rf(N)-g$. By Proposition~\ref{prop:prefix}, there is a
maximum exchange matching with recipient set $B^*$ and a set
$S\subseteq N\setminus B^*$ of size $h$ with $S\in\cO$. Fix this
matching and $S$ before drawing the priority order. For each resulting
exchange set $G$, the second stage can serve at least the patients
in $S\setminus G$. Since $|G|=g$,
\begin{equation}\label{eq:fixedloss}
 \rf(N)-\mathbb E\,|\seq|\ \le\ \mathbb E\,|S\cap G| .
\end{equation}
We prove that the right-hand side is at most $2(g+h)/9$.
For $h=0$ the claim is immediate.

\emph{Step 2. Represent the priority exchange on components.}
Apply the Gallai--Edmonds decomposition
\citep[Lemma~2 and Section~3.4]{RSU05}. Let $D$ be the underdemanded
patients defined in Section~\ref{sec:underdemanded}, $A$ their
neighbors outside $D$, and $C=N\setminus(A\cup D)$. Write $a=|A|$
and index the components of the graph induced by $D$ by a set $I$.
Each component $D_j$, $j\in I$, has odd size $m_j$ and is
factor-critical, meaning that it admits a perfect matching after
any one of its vertices is deleted.

Every maximum matching covers $C$ internally and matches the members
of $A$ to distinct adjacent components. Those components are covered
in full, while each remaining component has exactly one uncovered
patient. Conversely, any pairing of all members of $A$ with distinct
adjacent components can be completed to a maximum matching. In a
component paired with $A$, match the remaining vertices internally
after removing the endpoint of the edge to $A$. In any other component
one may leave any specified vertex unmatched. Thus
\begin{equation}\label{eq:gedcount}
                g=|C|+2a+\sum_{j\in I}(m_j-1).
\end{equation}

Let $\mathcal M_A$ be the transversal matroid on $I$ in which a set
of components is independent if it can be matched to distinct members
of $A$. It has rank $a$. Let $J=\{j\in I:S\cap D_j\ne\varnothing\}$.
Every patient in $S$ is underdemanded. Since the fixed matching omits
all of $S$, every $j\in J$ contains exactly one member of $S$ and
$|J|=h$. The components that the fixed matching pairs with $A$ form
a base $T$ of $\mathcal M_A$ disjoint from $J$.

Generate priorities by independent uniform draws on $[0,1]$, with
smaller draws giving higher priority. Let $Y_j$ be the largest draw
in $D_j$. The $Y_j$ are independent with
$\Pr(Y_j\le t)=t^{m_j}$ for $0\le t\le1$. By symmetry, the identity
of the last patient in each component is uniform within that component
and independent of the entire vector of component times.

For a fixed choice of components to cover in full, the priority
exchange omits the last patient of each remaining component. All other
patients are covered under every such choice. Comparing the resulting
recipient vectors therefore amounts to comparing the inclusion of the
last patients in increasing order of $Y_j$. As in
\citet[Section~3.4]{RSU05}, the fully covered components in $D$ form
the greedy base $L$ of $\mathcal M_A$ in this order. Conditional on
the component times, the member of $S$ in $D_j$ exchanges with
probability one if $j\in L$ and $1-1/m_j$ otherwise. Consequently
\begin{equation}\label{eq:componentloss}
 \mathbb E\,|S\cap G|=
 \sum_{j\in J}\left(1-\frac{1}{m_j}\right)
          +\mathbb E\sum_{j\in J\cap L}\frac{1}{m_j}.
\end{equation}

\emph{Step 3. Pair the components on which the two bases differ.}
For every realization, pair each $j\in L\setminus T$ with a distinct
$b\in T\setminus L$ such that $(L\setminus\{j\})\cup\{b\}$ is a base.
To prove existence, form the bipartite graph of these permissible
exchanges. The fundamental circuit of $b$ relative to $L$ is the
unique circuit in $L\cup\{b\}$. Its members in $L\setminus T$ are
exactly the neighbors of $b$.

For $W\subseteq L\setminus T$, let $\Gamma(W)$ be its neighbor set.
Any $b\in(T\setminus L)\setminus\Gamma(W)$ has its fundamental circuit
contained in $(L\setminus W)\cup\{b\}$, so $b$ lies in the closure of
$L\setminus W$. The common elements $T\cap L$ are already in
$L\setminus W$. Hence $T\setminus\Gamma(W)$ lies in that closure,
whose rank is $a-|W|$. Independence of $T$ implies
$a-|\Gamma(W)|\le a-|W|$. Hall's theorem gives the pairing.
In particular it pairs every $j\in J\cap L$, since $J\cap T$ is empty.

\emph{Step 4. Bound the contribution of full coverage.}
For each $b\in T$, hold all other component times fixed and let
$\tau_b$ be the first $t$ at which the components other than $b$
with times at most $t$ span $b$ in $\mathcal M_A$. Set $\tau_b=1$
if they never span it. Here a set spans $b$ if adjoining $b$ does
not raise its rank. The threshold $\tau_b$ is independent of $Y_b$.
Up to ties of probability zero, $b\notin L$ if and only if
$Y_b>\tau_b$.

For a pair $(j,b)$ from Step~3, we have $Y_j\le\tau_b$. Indeed,
$b$ is rejected. If $Y_j>\tau_b$, the greedy set selected through
time $\tau_b$ would span $b$ and be contained in $L\setminus\{j\}$.
This contradicts the independence of $(L\setminus\{j\})\cup\{b\}$.

Define the nondecreasing function $f(t)=\min\{1,t+1/3\}$. When
$j\in J\cap L$ has $m_j\ge3$, its term $1/m_j$ in the second sum
of~\eqref{eq:componentloss} is at most $1/3\le f(\tau_b)$.
For a singleton, $1\le f(\tau_b)+1-f(Y_j)$. Summing over the
distinct partners, then including the nonnegative corrections for
all singleton components in $J$, gives
\begin{equation}\label{eq:componentcharge}
 \sum_{j\in J\cap L}\frac1{m_j}
 \ \le\
 \sum_{b\in T\setminus L} f(\tau_b)
       +\sum_{\substack{j\in J\\m_j=1}}\bigl(1-f(Y_j)\bigr).
\end{equation}
Each singleton correction has expectation
$\int_0^{2/3}(2/3-t)\,dt=2/9$. For $b\in T$, conditional on the
other times, the expected contribution is
\[
 \mathbb E\!\left[\mathbf{1}_{\{b\notin L\}}f(\tau_b)
                    \,\middle|\,(Y_j)_{j\ne b}\right]
       =(1-\tau_b^{m_b})f(\tau_b).
\]
For every odd integer $m\ge1$ and $t\in[0,1]$,
\begin{equation}\label{eq:componentbound}
                    (1-t^m)f(t)\le \frac{2(m+1)}9 .
\end{equation}
For $m=1$, the left side is at most
$(1-t)(t+1/3)=4/9-(t-1/3)^2$. For $m=3$, use $f(t)\le5/6$
if $t\le1/2$ and $1-t^3\le7/8$ otherwise. Both bounds are below
$8/9$. For $m\ge5$ the right side exceeds one.

\emph{Step 5. Sum the bounds.}
For odd $m\ge3$, $1-1/m\le2m/9$, since $(2m-3)(m-3)\ge0$.
For a singleton the first sum in~\eqref{eq:componentloss} contributes
zero, and its correction in~\eqref{eq:componentcharge} contributes
$2/9$ in expectation. Using~\eqref{eq:componentbound} for $T$ gives
\begin{align*}
 \mathbb E\,|S\cap G|
 &\le \frac29\left(\sum_{j\in J}m_j+\sum_{b\in T}(m_b+1)\right)\\
 &=\frac29\left(h+2a+\sum_{j\in J\cup T}(m_j-1)\right)
 \ \le\ \frac29(g+h).
\end{align*}
The equality uses $J\cap T=\varnothing$, $|J|=h$ and $|T|=a$.
The last inequality follows from~\eqref{eq:gedcount}. Substituting
in~\eqref{eq:fixedloss} proves~\eqref{eq:random}.

In the triangle with one option available to just one patient, the
eligible patient is left out of exchange with probability $1/3$.
Thus the expected count is $7/3$ and the optimum is three. This
proves sharpness. Proposition~\ref{prop:lotteries} gives the two
optimality statements and establishes that the rule satisfies both
requirements simultaneously.
\end{proof}

\section{Simulation design and replication}\label{app:simulation}
\begingroup
\small

\paragraph{Generation of pairs.}
We use the marginal distributions in Table~3 of the
\href{https://web.stanford.edu/~iashlagi/papers/MS-Kidney_Exchange.pdf}{authors'
version} of \citet{AshlagiRoth21}. The probabilities of blood types
O, A, B, and AB are $(0.4931,0.3205,0.1502,0.0362)$. Draw the
patient's and donor's blood types independently. Independently draw
the patient's panel reactive antibody (PRA) level $p$ from
\[
\begin{array}{c@{\quad}rrrrrr}
\toprule
p & 0 & 0.30 & 0.65 & 0.87 & 0.97 & 0.995\\
\Pr(p) & 0.6256 & 0.1648 & 0.0690 & 0.0506 & 0.0274 & 0.0626\\
\bottomrule
\end{array}
\]
A donation requires the donor's A and B antigens to be a subset of
the patient's and an independent tissue test to pass with probability
$1-p$. Discard compatible pairs until 20 incompatible pairs have
been drawn. Reverse the sampling order to obtain random priorities.
An exchange requires both cross-donations to pass. Apply the same
screens to two fresh independent donor draws in the donor-specific
design. In the common-list designs draw one independent uniform
number per patient and use it for both outside options and both thresholds.

\paragraph{Computation.}
Let $L(A)$ be the lexicographically best exchange set using only
pairs within $A$. Set $L(\varnothing)=\varnothing$. If the
highest-priority patient $i$ in $A$ has no neighbor in $A$, drop
$i$. Otherwise the optimum contains $i$. Take the lexicographically
best of
\[
          \{i,j\}\cup L(A\setminus\{i,j\})
       \quad\text{over }j\in A\text{ such that }r_{ij}=1.
\]
Cache each solution. For sequential priority, set $G=L(N)$ and add
the best feasible outside option set disjoint from $G$. For integrated priority,
maximize $S\cup L(N\setminus S)$ lexicographically over $S\in\cO$.
Section~\ref{sec:algorithm} gives a polynomial-time alternative.

\paragraph{Replication.}
Run \texttt{python3 Kidney\_Simulation.py} (Python 3.10 or later,
standard library) for 5,000 pools with seed $20261215$.
Use \texttt{-{}-csv draws.csv} to save draws and \texttt{-{}-check}
to verify the solver, including the measures in
Table~\ref{tab:magnitudes}, by exhaustive enumeration on four-patient
graphs with two outside options. The MCSE is the sample standard deviation of paired
count differences divided by $\sqrt{5000}$.

\paragraph{Larger pools.}
Table~\ref{tab:large} and the lower panels of
Table~\ref{tab:magnitudes} use 1,000 pools of 100 pairs, ten outside
options, and seed $20261216$. Each pool is generated once. The pairs,
the compatibility graph, the ten nondirected donors, and the uniform
numbers that define the common lists are drawn in sampling order exactly
as above. The two priority orders are then applied to this fixed pool as
permutations of its patients. In both pool sizes, random priority
ranks the last sampled pair first and proceeds in reverse sampling
order. Priority by sensitization ranks patients by decreasing PRA,
breaking ties in reverse sampling order. No random number is drawn after the
pool has been generated, so both panels use the same pairs, the same
compatibility graph, and the same eligibility lists. The code asserts in
every pool and design that the exchange-only count and the integrated
count are the same under the two orders. The sensitized list contains
the patients with $p\ge 0.87$. Recipient sets are computed from
maximum-weight matchings as in Section~\ref{sec:algorithm}. Run
\texttt{python3 Kidney\_Simulation.py -{}-extended}, which requires
the \texttt{networkx} package. The options \texttt{-{}-jobs 2} and
\texttt{-{}-csv draws.csv} run the pools in parallel and save the
pool-level results. With that package installed, \texttt{-{}-check}
also confirms that the maximum-weight formulation agrees with the
recursion above on 300 pools of 20 pairs. The number of underdemanded
patients is obtained by deleting each matched patient in turn and
recomputing a maximum matching.

\paragraph{Distributional measures.}
With recipient sets $\opt$ and $\seq$, the number of patients replaced is
$|\opt\setminus\seq|$, and the gaps $\Delta_k$ are differences of prefix
counts. The route-switch number $\sigma$ is zero when $\opt=\seq$ by
Proposition~\ref{prop:switch}. In the 20-pair pools it is otherwise
computed by enumerating the feasible sets $S\in\cO$ of outside
recipients contained in $\opt$ such that $\opt\setminus S$ has $g$
members and can be matched within itself, and minimizing $|S\cap G|$.
In the 100-pair pools it is computed from a maximum-weight matching of
the augmented graph restricted to $\opt$ and the outside options. With
$a=n(n+2)+1$ and $b=n+1$, an outside option edge has weight $a$ and an
exchange edge $\{i,j\}$ has weight $2a+2b+|\{i,j\}\cap G|$.
The value of $b$ exceeds any change in the third objective, and $a$
exceeds $nb+n$, the maximum variation in the last two objectives
together. The code checks the primary and secondary optima. For each
design it verifies~\eqref{eq:switches} and the equivalence between
zero switches and identical recipient sets. For common lists it
independently checks that the minimum number of switches equals the
number of entrants and the largest cutoff gap. When eligible patients
come first it also checks nesting of the recipient sets and equality
with the count gain.

\paragraph{Enumeration.}
Run \texttt{python3 Kidney\_Enumeration.py} for the full checks on
two through five patients. The script enumerates the exchange graphs
and outside feasibility families, using relabeling to cover priority
orders. It checks Theorems~\ref{thm:characterization}, \ref{thm:counts}
and~\ref{thm:bound}, Propositions~\ref{prop:underdemanded},
\ref{prop:graphs} and~\ref{prop:switch}, Lemma~\ref{lem:dual},
and Remark~\ref{rem:outsidefirst}. For each graph and outside
feasibility family, it averages the transplant count over all priority
orders in exact arithmetic. It verifies the $7/9$ guarantee of
Theorem~\ref{thm:random} and checks that the triangle with a single
eligible patient attains equality.

An additional check uses \texttt{python3 Kidney\_Enumeration.py
-{}-atlas} with \texttt{networkx}. It computes the worst expected
ratio for all $1{,}251$ unlabeled graphs on two through seven
vertices. For patient $i$, the probability of exchanging is
\[
 p_i=\sum_{P\subseteq N\setminus\{i\}}
 \frac{|P|!(n-1-|P|)!}{n!}
 \bigl[\rho(P\cup\{i\})-\rho(P)\bigr].
\]
The weight is the probability that precisely $P$ precedes $i$.
For each maximum exchange base $B$ and $1\le h\le n-g$, take the
$h$ largest $p_i$ among patients outside $B$, with corresponding set
$S$. Their sum is the largest right-hand side of~\eqref{eq:fixedloss}
for this $B$ and $h$. Giving each member of $S$ a distinct private
option and providing no other options attains the bound. The optimum
is $g+h$ and the realized loss is exactly $|S\cap G|$. Minimizing
over these choices therefore covers arbitrary eligibility systems
for this ratio calculation. Cases with $h=0$ incur no loss. The
minimum ratio is $1$ for two patients and $7/9$ at each size from
three through seven.

\par\endgroup

\bibliographystyle{apalike}
\bibliography{bibliog_revised}
\end{document}